\documentclass[11pt]{article}
\usepackage[T1]{fontenc}
\usepackage[utf8]{inputenc}
\usepackage{amsmath,amssymb,amsthm}
\usepackage{booktabs}
\usepackage{array}
\usepackage{tikz}
\usetikzlibrary{arrows.meta}
\usepackage[margin=1in]{geometry}
\usepackage{enumitem}
\usepackage[hidelinks]{hyperref}

\theoremstyle{plain}
\newtheorem{theorem}{Theorem}[section]
\newtheorem{lemma}[theorem]{Lemma}
\newtheorem{proposition}[theorem]{Proposition}
\newtheorem{corollary}[theorem]{Corollary}
\theoremstyle{definition}
\newtheorem{definition}[theorem]{Definition}
\newtheorem{example}[theorem]{Example}
\newtheorem{remark}[theorem]{Remark}
\newtheorem{problem}[theorem]{Problem}

\newcommand{\REC}{\mathrm{REC}}
\newcommand{\Size}{\mathrm{Size}}
\newcommand{\Bigk}{\mathrm{Big}_k}
\newcommand{\dom}{\mathrm{dom}}
\newcommand{\N}{\mathbb{N}}
\newcommand{\LM}[1]{\mathcal{L}_{#1}}
\newcommand{\AD}{A_D}
\newcommand{\comp}{\mathrm{comp}}

\newcommand{\sm}[2]{s_{#1}^{#2}}   

\title{Blackboards on Trees : Cooperating Distributed Bottom-up Tree Automata 
and the Synchronising Power of Block Modes}
\author{Ajeesh Ramanujan\\College of Engineering Trivandrum\\Keralam, India.\\ ajeesh@cet.ac.in}
\date{}

\begin{document}
\maketitle

\begin{abstract}
This paper  introduces and studies cooperating distributed (blackboard-style) bottom-up tree automata (CDTA): several components, each a set of transition rules over a common state set, take turns rewriting one partially evaluated input tree. Control passes between components according to the classical protocols: the $\ast$-, $t$-, $=k$, $\ge k$ and $\le k$ modes.

 Accepting computations in the non-$t$ modes are characterised as partitions of the nodes of the tree into component-homogeneous blocks with an acyclic quotient. The $\ast$-, $\le k$, $=1$ and $\ge1$ modes characterise exactly the regular tree languages $\REC$, and every mode is regular on monadic trees. For every $k\ge2$, two components suffice for the $=k$ and $\ge k$ modes to accept a non-regular language, and one component never does. The inclusions between the resulting classes and $\REC$ are determined completely. The $t$-mode has its own schedule characterisation (a chain of ideals with a stuckness condition), but whether it exceeds $\REC$ is open, as is the hierarchy in the number of components.

\end{abstract}

\section{Introduction}

Finite tree automata extend word automata from strings to ranked trees. They were introduced to settle decision problems in logic \cite{ThatcherWright68,Doner70}, and the theory of regular tree languages is by now classical \cite{GecsegSteinby84,GecsegSteinby97,TATA}. Bottom-up automata, deterministic or not, and nondeterministic top-down automata recognise the same class $\REC$, whereas deterministic top-down automata are strictly weaker \cite{TATA}. Restricting the way an automaton traverses its input can also lose power: tree-walking automata recognise only a proper subclass of $\REC$ and cannot in general be determinised \cite{AhoUllman71,BC06,BC08}. Tree automata and transducers \cite{Engelfriet75} are used in term rewriting and verification \cite{TATA}, and in XML processing, where schema languages correspond to regular tree languages and their subclasses \cite{Neven02,MMLK05,Schwentick07}.

In cooperating distributed (CD) grammar systems several grammars rewrite one common sentential form in turn \cite{MeersmanRozenberg78,CDKP94,DPR97,Paun95}. This is the blackboard model of problem solving \cite{Nii86}: one agent works on the blackboard, then yields to another, and the question is when it yields. The classical protocols answer as follows \cite{CsuhajDassow90,CDKP94}. A component yields when it can no longer proceed ($t$-mode), at any moment ($\ast$-mode), after exactly $k$ steps ($=k$), after at least $k$ steps ($\ge k$), or after at most $k$ steps ($\le k$). The idea has been transferred to automata, where components are sets of transitions working on one input \cite{KBH99}. For word automata, where a computation is one linear pass, distribution leaves the regular languages intact, whereas for grammar systems and stronger automaton models the protocol changes the generated class.

Trees make the blackboard model more interesting than words. A bottom-up computation on a tree is not a single thread: the subtrees below a node are evaluated independently and in any order. An ordinary finite tree automaton cannot compare two such branches. The state at a node summarises only the subtree below it, the branches meet only at their common ancestor, and a pumping argument shows that the equal lengths of two chains cannot be checked (Lemma~\ref{lem:pump}). A block-counting protocol adds something a finite tree automaton does not have: a constraint on the whole computation rather than on any single branch. When the protocol demands that a block of exactly $k$ consecutive steps be done by one component, those $k$ steps may belong to $k$ different branches, so the number of steps taken in each branch is coupled to the others without any state being passed between them. Whether, and for which modes, this synchronisation really gives more than regularity is the subject of this paper. A first study of cooperating distributed bottom-up tree automata was made in \cite{KR13}, which defined the five modes and gave examples; here the theory is developed systematically.

The paper fixes a model in which every computation has exactly as many steps as the tree has nodes, and shows that its computations (outside the $t$-mode) are exactly the partitions of the node set into component-homogeneous blocks with an acyclic quotient graph (Lemma~\ref{lem:schedule}); a similar statement holds for the $t$-mode (Lemma~\ref{lem:tschedule}). This turns questions about interleavings of independent branches into questions about partitions of trees. The main results are:
\begin{enumerate}[nosep]
\item The $\ast$-, $\le k$, $=1$ and $\ge1$ modes collapse to $\REC$ (Prop.~\ref{prop:collapse}); with one component every mode gives only regular languages cut by a size condition (Prop.~\ref{prop:size}); on monadic trees (words) every mode is regular (Prop.~\ref{prop:monadic}).
\item For every $k\ge2$ there is a two-component automaton accepting a non-regular language in both the $=k$ and the $\ge k$ mode (Thm~\ref{thm:main}). Two components are therefore necessary and sufficient to leave $\REC$.
\item The inclusions between all classes $\LM{=k}$, $\LM{\ge k}$ and $\REC$ are completely determined (Prop.~\ref{prop:inclusions}).
\item Open problems, notably whether the $t$-mode exceeds $\REC$ and whether the hierarchy in the number of components is strict (Section~\ref{sec:open}).
\end{enumerate}
Together these results delimit where blackboard cooperation on trees gains power: block-counting protocols ($=k$, $\ge k$) do, free or bounded switching does not, and the $t$-mode remains unresolved.

The collapse of the $\ast$-, $\le k$, $=1$ and $\ge1$ modes to $\REC$ (Prop.~\ref{prop:collapse}) is the baseline against which the power of the $=k$ and $\ge k$ modes is measured. It rests on the convention that the next block may be performed by the same component (Remark~\ref{rem:next}): a computation can always be cut into blocks of length $1$, and then nothing is constrained. If consecutive blocks had to use different components, a block of length $1$ would force a switch at every step and the argument would not apply; this is why the strict-switch variant of \cite{KR13} is a different problem (Problem~\ref{prob:strict}). The one-component result (Prop.~\ref{prop:size}) is equally basic: with one component every mode gives only a regular language, so two components are necessary for non-regularity.

\subsection{Relation to the preliminary paper \cite{KR13}}\label{sec:prelim-rel}

The present paper develops the preliminary study \cite{KR13} by K.~Krithivasan and A.~Ramanujan. \cite{KR13} defined distributed bottom-up tree automata with the five cooperation modes, showed that the $\ast$-mode does not increase the power whereas the other modes do (in particular it proves a non-regularity result for the $t$-mode), and stated two conjectures about the $=k$ mode. The models differ in ways that matter for the results. \cite{KR13} uses component-specific state sets and state-to-state transitions, so a phase may contain steps that do not consume an input node, and it requires control to move to a different component after each phase. Here there is a common state set, every step rewrites exactly one input node, and the next component may be any component, including the same one (Remark~\ref{rem:next}). Table~\ref{tab:prelim} compares the two papers. The entries for \cite{KR13} summarise that paper as described by the authors.

\begin{table}[ht]
\centering
\caption{Comparison with the preliminary paper \cite{KR13}.}\label{tab:prelim}
\small
\begin{tabular}{p{2.6cm}p{5.0cm}p{7.4cm}}
\toprule
Aspect & Preliminary paper \cite{KR13} & Present manuscript\\
\midrule
State sets & Component-specific state sets & Common state set $Q$ (Def.~\ref{def:cdta})\\
Transition rules & Tree transitions and state-to-state transitions & Tree-node rewriting transitions\\
Computation steps & May include state-to-state transitions & Every step rewrites one input node\\
Number of steps & Not necessarily equal to the number of input nodes & Exactly $|t|$\\
Component switching & Different component required after a phase & Same component may be selected again in the non-$t$ modes (Remark~\ref{rem:next}); in the $t$-mode consecutive blocks differ because of stuckness (Lemma~\ref{lem:tschedule})\\
Cooperation modes & Five classical modes defined & Systematic analysis of all five modes\\
$\ast$-mode & No increase in power & $\LM{\ast}=\REC$ (Prop.~\ref{prop:collapse})\\
Other modes & Increase the power (abstract of \cite{KR13}) & $\le k$, $=1$, $\ge1$ collapse to $\REC$ (Prop.~\ref{prop:collapse}); $=k$ and $\ge k$ exceed $\REC$ with two components (Thm~\ref{thm:main})\\
$t$-mode & Non-regularity established & Whether the mode exceeds $\REC$ is open (Problem~\ref{prob:t})\\
$=k$ mode & Two conjectures stated & Non-regularity established for two components and $k\ge2$ (Thm~\ref{thm:main}); the conjectures, as transferred, are contradicted (below)\\
Schedule characterisation & Preliminary treatment & Acyclic quotient (Lemma~\ref{lem:schedule}) and ordered-ideal (Lemma~\ref{lem:tschedule}) characterisations\\
Inclusion structure & Preliminary observations & Class-level inclusion results (Prop.~\ref{prop:inclusions}, Cor.~\ref{cor:divis})\\

\bottomrule
\end{tabular}
\end{table}

In \cite{KR13} a state-to-state transition changes the state of a component without consuming an input node. A computation of \cite{KR13} therefore need not have $|t|$ steps, and such transitions can add steps to a phase (relevant for the $=k$ and $\ge k$ modes) and can keep a component from being stuck (relevant for the $t$-mode). The present model has no such transitions: every step rewrites one node, and a computation has exactly $|t|$ steps. The schedule characterisations (Lemmas~\ref{lem:schedule} and~\ref{lem:tschedule}) rely on this.

\cite{KR13} states the following for its distributed tree automata (DNTA): Conjecture~1, ``Any DNTA $D$ working in $=k$ mode with 2 components is recognizable''; Conjecture~2, ``For any DNTA working in $=k$-mode, there is a DNTA working in $=1$-mode.'' Here \emph{recognizable} means regular, and Conjecture~2 is read as asserting an equivalent automaton, one accepting the same language. To transfer them, read a DNTA as a CDTA, \emph{recognizable} as belonging to $\REC$, and the $=1$-mode as the class $\LM{=1}$, which equals $\REC$ (Prop.~\ref{prop:collapse}). Under this reading, Conjecture~1 (for $k\ge2$) is contradicted by Thm~\ref{thm:main}, which gives a two-component CDTA in the $=k$ mode accepting the non-regular language $L_k$. Conjecture~2 (for $k\ge2$) is contradicted by Prop.~\ref{prop:inclusions}(a): $\LM{=k}\not\subseteq\REC=\LM{=1}$, so $L_k$ has no equivalent CDTA in the $=1$ mode. For $k=1$ both statements hold trivially. The transfer ignores the differences listed above, so neither conjecture is refuted in the model of \cite{KR13} itself; the strict-switch variant, with component-specific state sets and state-to-state transitions, is not treated here (Problem~\ref{prob:strict}).

\cite{KR13} proves that a distributed tree automaton in the $t$-mode can accept a non-regular language, whereas Problem~\ref{prob:t} leaves open whether $\LM{t}$ exceeds $\REC$. This is not a contradiction, because the models differ, and we do not claim to settle the question of \cite{KR13}. The earlier result does not transfer, for the following reasons.
\begin{itemize}[nosep]
\item State-to-state transitions are moves that do not consume a node, so in the model of \cite{KR13} they can keep a component from being stuck and thereby control where a phase ends. In the present model stuckness depends only on the rules applicable at frontier nodes (Lemma~\ref{lem:tschedule}), and there is no such extra control.
\item They cannot be represented by node-rewriting rules, because every step here consumes one input node. Any simulation would change the number of steps in each block and the stuckness of components.
\item Component-specific state sets can be embedded in a common state set by taking the disjoint union of the sets. The hand-over between components then needs exactly the state-to-state transitions that the present model lacks. Eliminating them as one eliminates $\varepsilon$-rules in an ordinary tree automaton changes step counts and stuckness for the same reason.
\item Whether the earlier construction can be adapted to the present model is not known to us. The construction $D_k$ of Section~\ref{sec:power}, which works in the $=k$ and $\ge k$ modes, does not work in the $t$-mode (Example~\ref{ex:tD2}).
\item The question therefore remains open under the present semantics: we have neither a non-regular language in $\LM{t}$ nor a proof that $\LM{t}=\REC$ (Problem~\ref{prob:t}).
\end{itemize}

Under the present convention the $\le k$, $=1$ and $\ge1$ modes collapse to $\ast$ and hence to $\REC$ (Prop.~\ref{prop:collapse}). The results of this paper concern the present model. They supersede claims of \cite{KR13} only where those claims concern this model, which is the case for the two conjectures above and not for the $t$-mode result.

The results of this paper fall into three groups relative to \cite{KR13}: inherited, adapted to the present model, and new.
\begin{center}\small
\begin{tabular}{>{\raggedright\arraybackslash}p{6.6cm}>{\raggedright\arraybackslash}p{8.2cm}}
\toprule
Result & Status relative to \cite{KR13}\\
\midrule
The five cooperation modes and the notion of a distributed bottom-up tree automaton & Inherited from \cite{KR13}; the model is redefined here (common state set, no state-to-state transitions)\\
The $\ast$-mode adds no power & Stated in \cite{KR13} for its model; adapted and proved here for the present model (Prop.~\ref{prop:collapse})\\
$\le k$, $=1$, $\ge1$ collapse to $\REC$ & New; it depends on the same-component convention (Prop.~\ref{prop:collapse})\\
One-component and monadic cases & New (Props.~\ref{prop:size}, \ref{prop:monadic})\\
Schedule characterisations & New (Lemmas~\ref{lem:schedule}, \ref{lem:tschedule})\\
A two-component non-regular language in the $=k$ and $\ge k$ modes & New; the principal technical contribution ($D_k$, Thm~\ref{thm:main})\\
Inclusion structure & New (Prop.~\ref{prop:inclusions}, Cor.~\ref{cor:divis})\\
Contradiction of the transferred conjectures & A consequence of Thm~\ref{thm:main} together with Prop.~\ref{prop:collapse} and~\ref{prop:inclusions}(a), not an independent contribution\\
The $t$-mode & \cite{KR13} proves non-regularity in its own model; in the present model the question is open (Problem~\ref{prob:t})\\
\bottomrule
\end{tabular}
\end{center}

The two semantics differ in five features, and each of them affects what block-counting and stuckness can achieve. The entries for \cite{KR13} are as described by the authors.
\begin{center}\small
\begin{tabular}{>{\raggedright\arraybackslash}p{2.2cm}>{\raggedright\arraybackslash}p{3.2cm}>{\raggedright\arraybackslash}p{3.4cm}>{\raggedright\arraybackslash}p{5.4cm}}
\toprule
Feature & In \cite{KR13} & Present model & Effect on synchronisation\\
\midrule
Steps that consume no node & State-to-state transitions are such steps & None; every step rewrites one node & In the $=k$ and $\ge k$ modes such steps can change the length of a phase without touching the tree. Here a block of length $k$ consists of $k$ nodes, so block sizes sum to $|t|$ and the size constraints of Prop.~\ref{prop:size}(1) hold\\
Number of steps & Not necessarily $|t|$ & Exactly $|t|$ & The schedule lemmas count nodes; Lemma~\ref{lem:schedule} needs a bijection between steps and nodes\\
Stuckness in the $t$-mode & A move without a node can keep a component from being stuck & Stuckness depends only on the rules applicable at frontier nodes (Lemma~\ref{lem:tschedule}) & In \cite{KR13} extra control over where a phase ends, none here\\
State sets & Component-specific & Common & Hand-over of states between components needs translation steps in \cite{KR13} and is free here\\
Switching & A different component after each phase & Any component, including the same one (Remark~\ref{rem:next}) & Block decompositions are not unique here, and $\le k$, $=1$, $\ge1$ collapse\\
\bottomrule
\end{tabular}
\end{center}

The main new technical contribution of the paper is the two-component automaton $D_k$ and the proof of Thm~\ref{thm:main} that it accepts the non-regular language $L_k$ in both the $=k$ and the $\ge k$ mode. \cite{KR13} stated the regularity of two-component $=k$ automata as a conjecture, so $D_k$ does not develop an $=k$ construction of \cite{KR13}. Its design needs a common state set shared by both components and every step consuming one input node. The contradiction of the transferred conjectures is a consequence of this construction (together with Prop.~\ref{prop:collapse} and Prop.~\ref{prop:inclusions}(a)), not an independent contribution of the same magnitude. We make no claim that $D_k$ is related to the $t$-mode construction of \cite{KR13}.

\paragraph{Related work.}
Several formalisms let a finite tree automaton relate parts of a tree that are far apart. They differ from the schedule-based synchronisation of this paper in what is compared, where, and by which mechanism.
\begin{center}\small
\begin{tabular}{>{\raggedright\arraybackslash}p{3.4cm}>{\raggedright\arraybackslash}p{3.4cm}>{\raggedright\arraybackslash}p{3.4cm}>{\raggedright\arraybackslash}p{4.0cm}}
\toprule
Formalism & What is compared & Where & Mechanism\\
\midrule
Tree automata with global equality and disequality constraints \cite{FTT08} & Whole subtrees: two subtrees must be equal, or different & Positions reached in given states, anywhere in the tree & A constraint on the accepting run\\
MSO with cardinality constraints \cite{KR03} & Numbers of nodes in sets of nodes defined in the logic & Arbitrary sets of positions & Arithmetic constraints on set sizes inside a formula\\
Presburger tree automata \cite{SSMH04} & Numbers of children of a node that are in each state & The children of a single node (local) & An arithmetic constraint inside a rule\\
CDTA (this paper) & Numbers of steps between component switches & Independent branches; no quantity is read off the tree & Existence of a block schedule: component-homogeneous blocks of prescribed size with acyclic quotient (Lemma~\ref{lem:schedule})\\
\bottomrule
\end{tabular}
\end{center}
The precise differences are the following.
\begin{enumerate}[nosep]
\item \emph{Quantity.} \cite{FTT08} compares the content of subtrees, and \cite{KR03} and \cite{SSMH04} compare numbers of nodes or of siblings, which are properties of the tree and its run. A CDTA compares nothing in the tree directly. The equality of chain lengths in $L_k$ is a consequence of a constraint on the schedule, namely that every block of $k$ steps uses one component, together with the alternation of components along each chain (Claims~3 to~5 of Thm~\ref{thm:main}).
\item \emph{Quantifier.} The constraints in \cite{FTT08,KR03,SSMH04} are properties of the input tree and the run. The CDTA constraint is existential over a further object, a partition of the nodes into blocks, and it involves an acyclicity condition that has no counterpart in those formalisms.
\item \emph{Granularity.} A block constraint involves a fixed number $k$. Unbounded counts arise only through the interplay of many blocks and the alternation of components, whereas \cite{KR03} and \cite{SSMH04} state unbounded arithmetic directly.
\item \emph{What is open.} Whether $\LM{=k}$ is contained in any of the formalisms, and which of their languages lie in $\LM{=k}$ (for instance, the trees with as many $a$-labelled as $b$-labelled nodes), is open (Problem~\ref{prob:place}).
\end{enumerate}

The paper is organized as follows. Section~\ref{sec:prelim} fixes notation. Section~\ref{sec:model} defines the model and proves the schedule characterisations. Section~\ref{sec:elementary} collects elementary properties. Section~\ref{sec:power} contains the main separation results. Section~\ref{sec:open} lists open problems, and Section~\ref{sec:conclusion} concludes.

\section{Preliminaries}\label{sec:prelim}

A ranked alphabet $\Sigma$ is a finite set with a rank function; $\Sigma_r$ is the set of symbols of rank $r$. A tree $t$ is a finite prefix-closed partial map from $\N^*$ to $\Sigma$ satisfying the usual arity condition. $\dom(t)$ is its set of nodes, $|t|=|\dom(t)|$ its size, $T(\Sigma)$ the set of trees, $t|_p$ the subtree at $p$, and $t[p\leftarrow s]$ replacement. Assume $\Sigma_0\neq\emptyset$. This is equivalent to $T(\Sigma)\ne\emptyset$, because every finite tree has a leaf, labelled by a symbol of rank $0$. If $\Sigma_0=\emptyset$ there are no finite trees, every language over $\Sigma$ is empty, and the empty language is its own complement $T(\Sigma)\setminus\emptyset=\emptyset$; all classes, closure properties and decision problems then degenerate, which is why this case is excluded. The assumption is used wherever a one-node tree $a\in\Sigma_0$ is needed, in particular for Prop.~\ref{prop:inclusions}(a). Infinite trees are not considered.

A (nondeterministic, $\varepsilon$-free) finite tree automaton is $A=(Q,\Sigma,F,\Delta)$ with rules $f(q_1,\dots,q_r)\to q$, $f\in\Sigma_r$. A \emph{run} on $t$ is a map $\rho:\dom(t)\to Q$ such that every node $p$ with $t(p)=f$ and children $p1,\dots,pr$ carries a rule $f(\rho(p1),\dots,\rho(pr))\to\rho(p)$; it is accepting if $\rho(\varepsilon)\in F$. $L(A)$ is the set of trees with an accepting run, and $\REC$ the class of such languages. A \emph{relabeling} is a map $h:\Sigma\to\Sigma'$ with $\mathrm{rank}(h(f))=\mathrm{rank}(f)$, extended node-wise to trees. The following standard facts are used \cite{TATA}.
\begin{itemize}[nosep]
\item $\REC$ is effectively closed under Boolean operations, relabelings and inverse relabelings, and is accepted by complete deterministic bottom-up automata (DFTA).
\item For $k\ge1$ the languages $\Size_k=\{t: k\mid |t|\}$ and $\Bigk=\{t:|t|\ge k\}$ are in $\REC$.
\item Emptiness and finiteness of NFTA are decidable in linear time; universality, inclusion and equivalence are EXPTIME-complete.
\end{itemize}

\begin{lemma}[path pumping]\label{lem:pump}
Let $A$ have $N$ states, let $\rho$ be an accepting run of $A$ on $t\in L(A)$, and let $\pi$ be a path of $t$, that is, a sequence of nodes each of which is a child of the previous one, with more than $N$ nodes. Then $\pi$ contains two nodes $p$ and $p'$ with $\rho(p)=\rho(p')$, where $p$ lies above $p'$ (closer to the root), and $t[p\leftarrow t|_{p'}]\in L(A)$.
\end{lemma}
\begin{proof}
The pigeonhole principle applied to the $\rho$-states of the nodes of $\pi$ gives $p$ and $p'$ with $p$ above $p'$. The run restricted to $t|_{p'}$ is a valid run at $p$ because the states agree, and the rest of the run is unchanged.
\end{proof}

\section{Cooperating Distributed Tree Automata}\label{sec:model}

\begin{definition}\label{def:cdta}
\textbf{(a) Automaton.} A CDTA is $D=(Q,\Sigma,F,\Delta_1,\dots,\Delta_n)$, where $Q$ is a finite set of states, $F\subseteq Q$ the final states, and each $\Delta_i$ (the $i$-th \emph{component}) is a finite set of rules $f(q_1,\dots,q_r)\to q$, $f\in\Sigma_r$, $r\ge0$. Put $\Delta(D)=\bigcup_i\Delta_i$ and let $\AD=(Q,\Sigma,F,\Delta(D))$ be the \emph{underlying automaton}.

\textbf{(b) Configurations, steps and computations.} Configurations are trees over $\Sigma\cup Q$ with states as leaves. A step of component $i$, written $c\Rightarrow_i c'$, replaces a subtree $f(q_1,\dots,q_r)$ whose children are all states by $q$, using a rule $f(q_1,\dots,q_r)\to q\in\Delta_i$; such a rule is \emph{applicable} in $c$. A computation on $t\in T(\Sigma)$ is $t=c_0\Rightarrow_{i_1}c_1\Rightarrow_{i_2}\cdots\Rightarrow_{i_m}c_m$ with $c_m\in F$. Every step removes exactly one node of $\Sigma$, so $m=|t|$; the word $i_1\cdots i_m\in[n]^m$ is the \emph{component word}.

A \emph{block decomposition} writes the component word as $u_1\cdots u_s$ where every $u_j=i_j^{\ell_j}$ is a non-empty constant word; consecutive blocks may have the same component (Remark~\ref{rem:next}). For a mode $M$ the decomposition must satisfy:
\begin{itemize}[nosep]
\item $\ast$: no condition; $=k$: $\ell_j=k$ for all $j$; $\ge k$: $\ell_j\ge k$ for all $j$; $\le k$: $1\le\ell_j\le k$ for all $j$;
\item $t$: for every $j<s$ no rule of $\Delta_{i_j}$ is applicable in the configuration reached after $u_j$.
\end{itemize}
$L_M(D)$ is the set of trees having a computation with a decomposition satisfying $M$. $\LM{M}(n)$ is the class of languages $L_M(D)$ with at most $n$ components, and $\LM{M}=\bigcup_n\LM{M}(n)$.
\end{definition}

\paragraph{Terminology.}
The following terms are used consistently from here on.
\begin{center}\small
\begin{tabular}{>{\raggedright\arraybackslash}p{3.4cm}>{\raggedright\arraybackslash}p{11.2cm}}
\toprule
Term & Meaning\\
\midrule
Step & One application of a rule, which rewrites one node; a computation on $t$ consists of $|t|$ steps\\
Block & A non-empty contiguous factor $u_j$ of the component word, taken in a block decomposition\\
Maximal run & A maximal sequence of consecutive identical component symbols in the component word\\
Block decomposition & A partition of the component word into blocks that satisfies the conditions of the selected mode\\
Phase & The word used for block in the preliminary paper \cite{KR13}; not used otherwise in this paper\\
$L(\AD)$ and $L_M(D)$ & The language of the underlying automaton, and the language of $D$ in mode $M$; they differ in general (Prop.~\ref{prop:mono}.)\\
\bottomrule
\end{tabular}
\end{center}
\textbf{Example.} The component word $AAAABB$ has the maximal runs $AAAA\mid BB$. In the $=2$ mode it has the block decomposition $AA\mid AA\mid BB$, in which the first two blocks use the same component. So blocks and maximal runs are different notions (Remark~\ref{rem:next}). Only in the $t$-mode do blocks and maximal runs coincide.

\begin{remark}\label{rem:init}
The initial component is arbitrary. Component-local state sets add nothing, since rules already restrict the states a component uses. In the $=k$, $\ge k$, $\le k$ modes the last block must also satisfy the length condition. In the $t$-mode no condition on the last block is needed, since the final configuration admits no step.
\end{remark}

\begin{remark}[block decompositions versus maximal runs]\label{rem:next}
After a block the next block may be performed by any component, including the one that just finished. A block decomposition is therefore not the same thing as the decomposition of the component word into maximal runs of equal symbols, and it need not be unique.
\begin{itemize}[nosep]
\item Let $R_1,\dots,R_r$ be the maximal runs of the component word, of lengths $L_1,\dots,L_r$. Every block lies inside one run, and a block decomposition is exactly a choice, for each run $R_j$, of a composition $L_j=\ell_{j,1}+\cdots+\ell_{j,s_j}$ into positive parts. Consecutive blocks inside one run have the same component.
\item The mode conditions are conditions on the parts. For $=k$ all parts equal $k$, so a decomposition exists iff $k$ divides every $L_j$. For $\ge k$ all parts are at least $k$, so a decomposition exists iff $L_j\ge k$ for every $j$. For $\le k$, $=1$, $\ge1$ and $\ast$ a decomposition always exists (all parts equal to $1$).
\item Example: the component word $AAAABB$ in the $=2$ mode has the decomposition $AA\mid AA\mid BB$, in which two consecutive blocks use $A$, while its maximal runs are $AAAA\mid BB$. In the $\ge2$ mode the same word has the two decompositions $AAAA\mid BB$ and $AA\mid AA\mid BB$.
\item The $t$-mode is different: a block ends only when its component is stuck, so the blocks are exactly the maximal runs (Lemma~\ref{lem:tschedule}) and the decomposition is unique.
\end{itemize}
This freedom is used essentially. The collapse of $\le k$, $=1$ and $\ge1$ to $\ast$ (Prop.~\ref{prop:collapse}) chooses blocks of length $1$ inside every run, and the inclusion $L_{=mk}(D)\subseteq L_{=k}(D)$ of Prop.~\ref{prop:mono} splits a block of length $mk$ into $m$ blocks of length $k$ with the same component. If a different component were required after each block, neither argument would apply, and we make no claim about that variant (Problem~\ref{prob:strict}).
\end{remark}

\begin{lemma}[schedule characterisation]\label{lem:schedule}
Let $M\in\{\ast,=k,\ge k,\le k\}$. Then $t\in L_M(D)$ iff there are an accepting run $\rho$ of $\AD$ on $t$, a map $\kappa:\dom(t)\to[n]$ such that the rule used at $p$ lies in $\Delta_{\kappa(p)}$, and a partition $\mathcal P$ of $\dom(t)$ into $\kappa$-homogeneous classes satisfying the size condition of $M$ (class size $=k$, $\ge k$, $\le k$, or unrestricted), such that the quotient digraph $G(\mathcal P)$ is acyclic. Here $G(\mathcal P)$ has an edge $B\to B'$ iff $B\neq B'$ and some node of $B$ is a child of a node of $B'$.
\end{lemma}
\begin{proof}
($\Rightarrow$) Let $t=c_0\Rightarrow\cdots\Rightarrow c_m$ be a computation with decomposition $u_1\cdots u_s$ satisfying $M$. Step $j$ rewrites one node $p_j$, and $j\mapsto p_j$ is a bijection onto $\dom(t)$. Put $\rho(p_j)=$ the state produced by step $j$ and $\kappa(p_j)=i_j$. The rule used at $p_j$ has left-hand side given by the states at the children of $p_j$; they were rewritten earlier and never change afterwards, so $\rho$ is a run of $\AD$, accepting since $c_m\in F$. Let the class $B_j$ consist of the nodes rewritten in block $u_j$; it is homogeneous of size $|u_j|$. If $p\in B$ is a child of $p'\in B'$ with $B\ne B'$, the step for $p$ precedes that for $p'$, so $B$ has a smaller block index. Every edge increases the index, hence $G(\mathcal P)$ is acyclic.

($\Leftarrow$) Order the classes $B_1,\dots,B_s$ topologically. Inside $B_j$ order the nodes by a linear extension of the child-before-parent order restricted to $B_j$; this handles the dependencies between nodes of the same block, which are not edges of $G(\mathcal P)$. In the concatenation every node follows its children: in the same class by the inner order, in different classes $B\to B'$ because $B$ precedes $B'$. Process nodes in this sequence, applying at $p$ the rule of $\rho$ taken from $\Delta_{\kappa(p)}$; its children carry exactly the required states, so every step is legal and ends in the single state $\rho(\varepsilon)\in F$. The component word is constant on each class and the classes are contiguous, so they are the blocks and satisfy the size condition.
\end{proof}

\paragraph{Inter-block and intra-block dependencies.}
Let $\preceq$ be the child-before-parent order on $\dom(t)$: $p\preceq q$ iff $p=q$ or $p$ is a descendant of $q$, so that $p$ must be rewritten no later than $q$. For a partition $\mathcal P$ the proof uses the two kinds of dependencies in different ways.
\begin{enumerate}[nosep]
\item $G(\mathcal P)$ is a directed graph whose vertices are the blocks, not the nodes of $t$.
\item An edge $B\to B'$ records a dependency between blocks: some node of $B$ must be rewritten before some node of $B'$. The arrows follow the direction of evaluation: an arrow leads from the block containing a child to the block containing its parent, so the sources of $G(\mathcal P)$ are the blocks that can be evaluated first.
\item Several node-level dependencies (child, parent) may give the same block-level edge. $G(\mathcal P)$ has at most one edge from $B$ to $B'$, and no loops, since an edge requires $B\ne B'$.
\item If $G(\mathcal P)$ is acyclic, it has a topological ordering of the blocks. This fixes the order in which the blocks occur in the computation.
\item A dependency between two nodes of the same block is not an edge of $G(\mathcal P)$. It is handled inside the block: the nodes of a block are ordered by a linear extension of $\preceq$ restricted to the block. Such an extension always exists, because the restriction of a partial order to a subset is a partial order.
\end{enumerate}
So the quotient graph captures the inter-block dependencies, and the linear extension inside each block handles the intra-block dependencies. Together they give a total order of $\dom(t)$ in which every node follows its children. Acyclicity of $G(\mathcal P)$ alone does not determine the order of the nodes inside a block; it only guarantees that the blocks can be put in a sequence in which every cross-block dependency goes forward.

\textbf{Illustration.} The tree $t=r_1(f(g_1(b_1),g_2(b_2)))$ of size $6$ with the partition $C_1=\{b_1,b_2\}$ (component $A$), $C_2=\{g_1,g_2\}$ (component $B$) and $C_3=\{f,r_1\}$ (component $B$), as in Example~\ref{ex:k3} with $k=2$ and $n=1$. The quotient graph is the path $C_1\to C_2\to C_3$, and its topological order gives the order of the blocks in the computation.
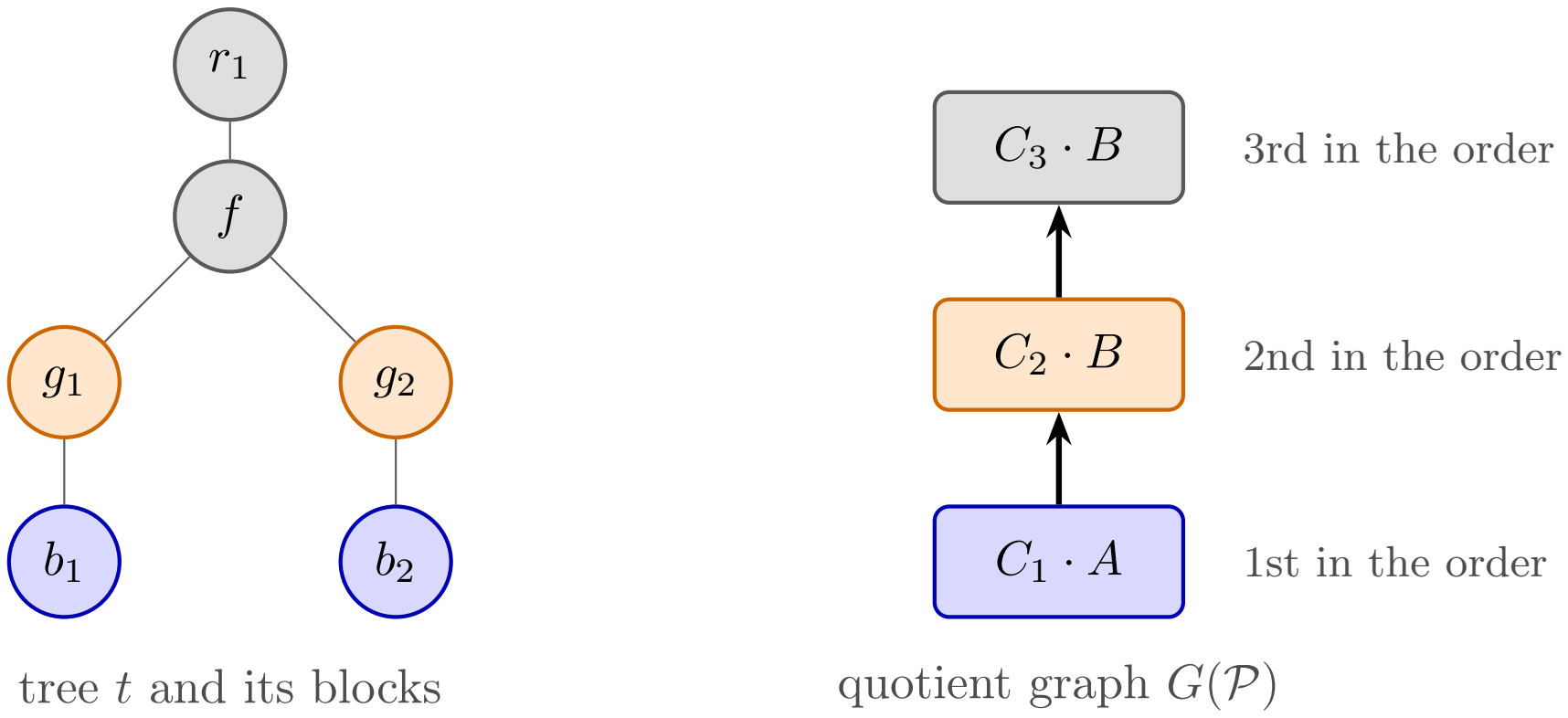
\begin{center}
\begin{tikzpicture}[x=1cm,y=1cm,
  nd/.style={circle,draw,thick,minimum size=0.8cm,inner sep=0pt,font=\small},
  ca/.style={fill=blue!15,draw=blue!70!black},
  cb/.style={fill=orange!20,draw=orange!80!black},
  cn/.style={fill=gray!25,draw=gray!70!black},
  bx/.style={rounded corners=3pt,draw,thick,minimum width=1.8cm,minimum height=0.8cm,font=\small\bfseries},
  te/.style={gray!70!black}]
\node[nd,cn] (r1) at (0,3.6) {$r_1$};
\node[nd,cn] (f)  at (0,2.5) {$f$};
\node[nd,cb] (g1) at (-1.2,1.3) {$g_1$};
\node[nd,cb] (g2) at (1.2,1.3) {$g_2$};
\node[nd,ca] (b1) at (-1.2,0) {$b_1$};
\node[nd,ca] (b2) at (1.2,0) {$b_2$};
\draw[te] (r1)--(f); \draw[te] (f)--(g1); \draw[te] (f)--(g2); \draw[te] (g1)--(b1); \draw[te] (g2)--(b2);
\node[bx,ca] (C1) at (6,0) {$C_1\cdot A$};
\node[bx,cb] (C2) at (6,1.5) {$C_2\cdot B$};
\node[bx,cn] (C3) at (6,3.0) {$C_3\cdot B$};
\draw[-{Stealth[length=2.4mm]},very thick] (C1)--(C2);
\draw[-{Stealth[length=2.4mm]},very thick] (C2)--(C3);
\node[font=\footnotesize,gray!60!black,anchor=west] at (7.2,0) {1st in the order};
\node[font=\footnotesize,gray!60!black,anchor=west] at (7.2,1.5) {2nd in the order};
\node[font=\footnotesize,gray!60!black,anchor=west] at (7.2,3.0) {3rd in the order};
\node[font=\small,gray!60!black] at (0,-0.9) {tree $t$ and its blocks};
\node[font=\small,gray!60!black] at (6,-0.9) {quotient graph $G(\mathcal P)$};
\end{tikzpicture}
\end{center}
Each arrow leads from the block of a child to the block of its parent. Inside $C_3$ the nodes follow the child-before-parent order: $f$, then $r_1$. The computation is $b_1,b_2\mid g_1,g_2\mid f,r_1$.

The lemma fails verbatim for the $t$-mode, since maximality refers to applicable rules in intermediate configurations. To state the $t$-mode version we first need the order in which nodes are evaluated and the sets of nodes evaluated at a given moment.

\paragraph{Child-before-parent order.}
Recall that $p\preceq q$ means that $p=q$ or $p$ is a descendant of $q$ (see the paragraph after Lemma~\ref{lem:schedule}). Then $p$ must be rewritten no later than $q$, and a computation is exactly a linear extension of this partial order: every node is rewritten after all its descendants.

\paragraph{Ideals.}
A set $I\subseteq\dom(t)$ is an \emph{ideal} if it is downward-closed under $\preceq$: $p\in I$ and $q\preceq p$ imply $q\in I$. Since $\preceq$ is generated by the child relation, this is equivalent to saying that $I$ contains all children of each of its members. It is a set of nodes that can have been evaluated at some moment, because when a node has been rewritten everything below it has been rewritten earlier.

\paragraph{Frontier.}
The \emph{frontier} of $I$ is $\mathrm{Front}(I)=\{p\notin I:\text{every child of }p\text{ belongs to }I\}$; a leaf outside $I$ always belongs to it. In the configuration reached after evaluating $I$, the nodes of $I$ have been replaced by states, so a node $p\notin I$ of the frontier appears as $t(p)(q_1,\dots,q_r)$ with state leaves as children. These are exactly the currently enabled input nodes: a step can only be made at them, and a node outside $I$ with a child outside $I$ is not ready yet. For a run $\rho$, a component $c$ is \emph{stuck at $I$} if no $p\in\mathrm{Front}(I)$ admits a rule of $\Delta_c$ with left-hand side $t(p)(\rho(p1),\dots,\rho(pr))$; in other words, $\Delta_c$ contains no rule $t(p)(\rho(p1),\dots,\rho(pr))\to q'$, for any state $q'$, at any frontier node $p$.

\paragraph{From a computation to a chain of ideals.}
After each prefix of a computation the set of rewritten nodes is an ideal, since a node is rewritten only after its children, and these sets increase along the computation. Taking the cumulative sets at the ends of the blocks gives a chain $\emptyset=I_0\subset I_1\subset\cdots\subset I_s=\dom(t)$, and the nodes of block $j$ are $I_j\setminus I_{j-1}$.

\paragraph{Why the stuckness condition is checked only at block ends.}
In the $t$-mode a component must keep working as long as it can. Inside a block, after every step but the last, the component is not stuck, because the next step of the same block is a step of that component; the computation itself witnesses this, and no separate condition is needed. The condition with content is at the end of a non-final block: the component must then be stuck, since otherwise the block would have had to continue. Whether it is stuck depends only on the configuration at that moment, that is, on the ideal $I_j$ (and the run $\rho$), not on the order of the steps inside the block. This is why a chain of ideals, rather than a sequence of steps, is the right object.

\begin{lemma}[$t$-mode schedule]\label{lem:tschedule}
$t\in L_t(D)$ iff there are an accepting run $\rho$ of $\AD$ on $t$, a map $\kappa$ as in Lemma~\ref{lem:schedule}, and a chain of ideals $\emptyset=I_0\subset I_1\subset\cdots\subset I_s=\dom(t)$ such that (i) $\kappa$ is constant, say $c_j$, on $I_j\setminus I_{j-1}$; (ii) for every $j<s$, the component $c_j$ is stuck at $I_j$.
\end{lemma}
\begin{proof}
Fix the run $\rho$ and an ideal $I$. The configuration $c_I$ reached after the nodes of $I$ have been rewritten is determined by $\rho$ and $I$:
\begin{itemize}[nosep]
\item Nodes of $I$ have been replaced by their states: every maximal node $q$ of $I$ (one whose parent is not in $I$) appears as the state leaf $\rho(q)$, and the nodes below it have disappeared.
\item Nodes outside $I$ remain as input symbols, with their labels $t(p)$.
\item A node $p$ outside $I$ is a frontier node of $I$ iff all its children lie in $I$, that is, iff in $c_I$ it has the form $t(p)(\rho(p1),\dots,\rho(pr))$ with state leaves as children (a node of rank $0$ outside $I$ is always a frontier node). These are exactly the nodes at which a step is possible.
\item A step of component $c$ is therefore possible in $c_I$ iff $c$ is not stuck at $I$; note that the rule need not produce the state $\rho(p)$, any state $q'$ counts.
\end{itemize}
Hence (ii) says exactly that component $c_j$ is stuck in the configuration $c_{I_j}$, which is the $t$-mode condition after block $j$. For ($\Rightarrow$), take $I_j$ to be the set of nodes rewritten in the first $j$ blocks. For ($\Leftarrow$), any chain of ideals gives blocks that can be linearised child-before-parent as in Lemma~\ref{lem:schedule}; the order inside a block does not matter for (ii), since (ii) refers only to $c_{I_j}$.

\emph{Why the last block carries no condition.} For $j=s$ we have $I_s=\dom(t)$, and $c_{I_s}$ is the single state leaf $\rho(\varepsilon)\in F$. Here $\mathrm{Front}(I_s)=\emptyset$, so no rule of any component is applicable and (ii) would hold automatically; this is why it is imposed only for $j<s$ (Remark~\ref{rem:init}).

\textbf{Consecutive blocks use different components.} This is a consequence of the stuckness condition: (ii) implies $c_{j+1}\ne c_j$. Indeed, a lowest node $p$ of the block $I_{j+1}\setminus I_j$ has all its children in $I_j$, so it belongs to $\mathrm{Front}(I_j)$, and the rule of $\rho$ at $p$ lies in $\Delta_{c_{j+1}}$. If $c_{j+1}=c_j$ this contradicts (ii).
\end{proof}

\paragraph{Worked example.}
Let $\Sigma=\{a,b,g\}$ with $a,b$ of rank $0$ and $g$ of rank $2$, and let $D$ have states $q,p,r$, final set $\{r\}$, $A=\{a\to q\}$ and $B=\{b\to p,\ g(q,p)\to r\}$. Take $t=g(a,b)$, with nodes $\varepsilon$ (the root, labelled $g$), $1$ (labelled $a$) and $2$ (labelled $b$). Both computations below are accepted in the $t$-mode.
\begin{center}\small
\begin{tabular}{cclcp{2.1cm}p{4.1cm}}
\toprule
Comp. & $j$ & Block (comp.: nodes) & Ideal $I_j$ & Frontier of $I_j$ & Stuck?\\
\midrule
1 & 0 & none & $\emptyset$ & $1,2$ & not applicable\\
1 & 1 & $A$: $1$ & $\{1\}$ & $2$ & $A$ has no rule for label $b$: stuck\\
1 & 2 & $B$: $2,\varepsilon$ & $\{1,2,\varepsilon\}$ & none & last block, no condition\\
2 & 1 & $B$: $2$ & $\{2\}$ & $1$ & $B$ has no rule for label $a$: stuck\\
2 & 2 & $A$: $1$ & $\{1,2\}$ & $\varepsilon$ & $A$ has no rule for $g$: stuck\\
2 & 3 & $B$: $\varepsilon$ & $\{1,2,\varepsilon\}$ & none & last block, no condition\\
\bottomrule
\end{tabular}
\end{center}
In computation 1 the component word is $ABB$, cut into the maximal runs $A\mid BB$. In computation 2 it is $BAB$, with three blocks. The ideals are nested, and each frontier is the set of enabled nodes: after $I_1=\{1\}$ in computation 1 only the leaf $2$ is enabled, since the root still waits for it. In both computations the component changes exactly where the current component is stuck.

\paragraph{Maximal runs versus arbitrary blocks.}
In the $t$-mode a component keeps working until it is stuck, so every block is a maximal run. Consequently consecutive blocks never use the same component (shown in the proof above), the blocks are exactly the maximal constant runs of the component word, and a boundary occurs exactly where the component word changes. The decomposition is therefore determined by the component word, and the only extra requirement is stuckness at the end of each non-final run. In the other modes the decomposition is a choice: by Remark~\ref{rem:next} consecutive blocks may use the same component, and one computation may admit several decompositions (for example a block of length $mk$ can be split into $m$ blocks of length $k$, Prop.~\ref{prop:mono}). This is why Lemma~\ref{lem:schedule} is stated for partitions into classes of prescribed size, whereas Lemma~\ref{lem:tschedule} needs a chain of ideals with a stuckness condition.

\begin{figure}[ht]
\centering
\begin{tikzpicture}[
  nd/.style={circle,draw,thick,minimum size=0.95cm,inner sep=0pt,font=\small},
  bx/.style={rounded corners=3pt,draw,thick,minimum width=1.9cm,minimum height=0.85cm,font=\small\bfseries},
  cx/.style={fill=blue!15,draw=blue!70!black},
  cxp/.style={fill=orange!20,draw=orange!80!black},
  cy/.style={fill=green!15,draw=green!50!black},
  cz/.style={fill=gray!25,draw=gray!70!black},
  te/.style={gray!70!black},
  cyc/.style={-{Stealth[length=2.4mm]},very thick,black},
  gra/.style={-{Stealth[length=2.2mm]},gray!70!black}]
\node[nd,cz] (r1) at (0,5) {$r_1$};
\node[nd,cz] (f)  at (0,3.9) {$f$};
\node[nd,cx]  (g12) at (-1.4,2.7) {$g_1^{(2)}$};
\node[nd,cy]  (g11) at (-1.4,1.5) {$g_1^{(1)}$};
\node[nd,cx]  (b1)  at (-1.4,0.3) {$b_1$};
\node[nd,cxp] (g22) at (1.4,2.7) {$g_2^{(2)}$};
\node[nd,cy]  (g21) at (1.4,1.5) {$g_2^{(1)}$};
\node[nd,cxp] (b2)  at (1.4,0.3) {$b_2$};
\draw[te] (r1)--(f); \draw[te] (f)--(g12); \draw[te] (f)--(g22);
\draw[te] (g12)--(g11); \draw[te] (g11)--(b1);
\draw[te] (g22)--(g21); \draw[te] (g21)--(b2);
\node[font=\small,gray!60!black] at (0,-0.6) {tree $t$, nodes coloured by block};
\node[bx,cx]  (X)  at (5.2,4.6) {$X\cdot A$};
\node[bx,cxp] (Xp) at (9.2,4.6) {$X'\cdot A$};
\node[bx,cy]  (Y)  at (7.2,2.6) {$Y\cdot B$};
\node[bx,cz]  (Z)  at (7.2,0.4) {$Z\cdot A$};
\draw[cyc] (X) to[bend left=14] (Y);
\draw[cyc] (Y) to[bend left=14] (X);
\draw[cyc] (Xp) to[bend right=14] (Y);
\draw[cyc] (Y) to[bend right=14] (Xp);
\draw[gra] (X) to[bend right=40] (Z);
\draw[gra] (Xp) to[bend left=40] (Z);
\node[font=\small,gray!60!black] at (7.2,-0.6) {quotient graph $G(\mathcal P)$};
\end{tikzpicture}
\caption{Example~\ref{ex:cycle}: the tree $t$ with its four blocks (left) and the quotient graph $G(\mathcal P)$ (right); the letter after a block name is its component. Every block is homogeneous of size $2$, yet the bold arrows form the cycles $X\to Y\to X$ and $X'\to Y\to X'$: $b_1\in X$ is a child of $g_1^{(1)}\in Y$, and $g_1^{(1)}\in Y$ is a child of $g_1^{(2)}\in X$. No linear order of the blocks respects both directions.}\label{fig:cycle}
\end{figure}
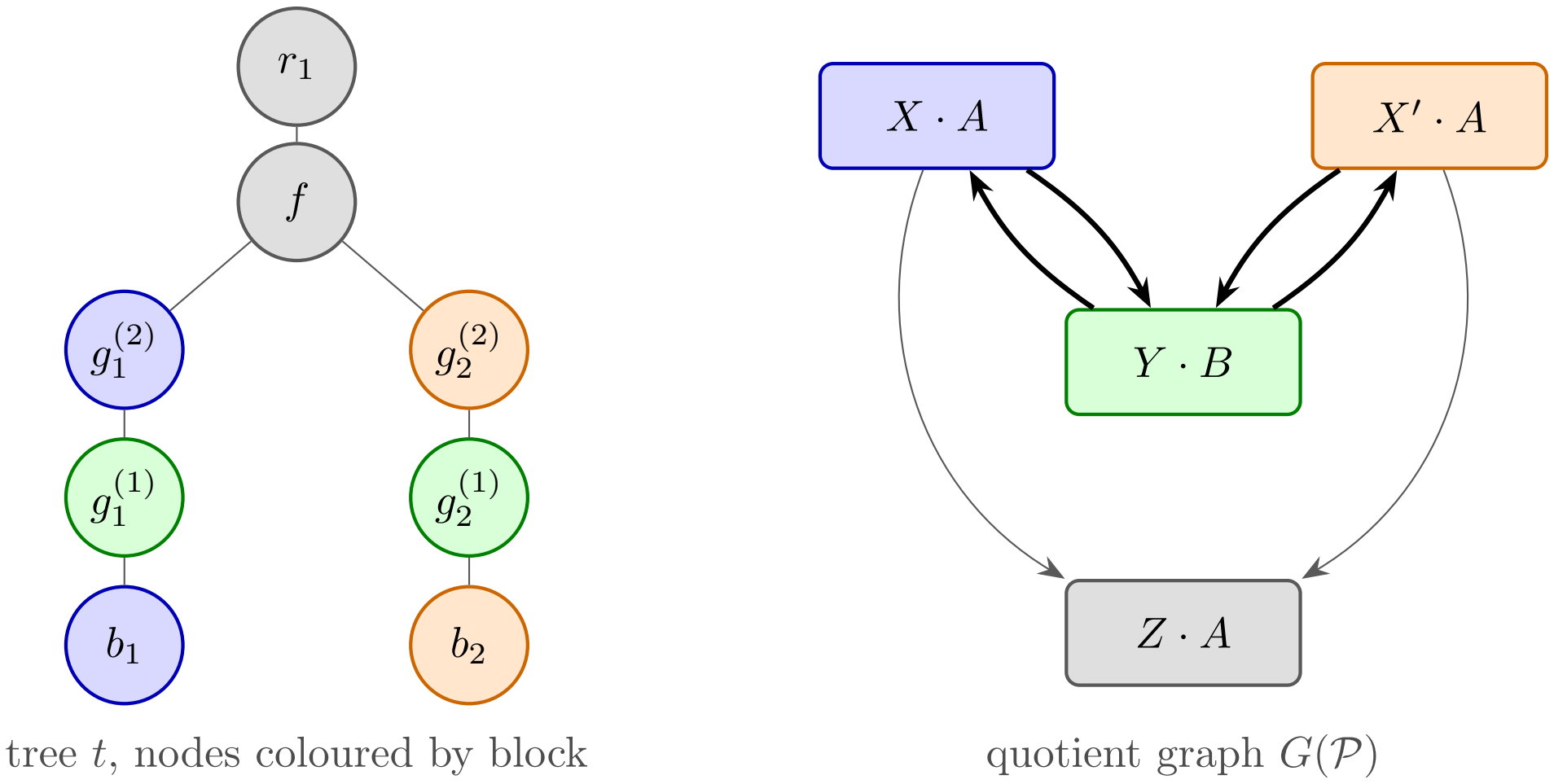

\begin{example}[why acyclicity is needed]\label{ex:cycle}
Let $t=r_1(f(g_1^2(b_1),g_2^2(b_2)))$ and $D_2$ the automaton of Section~\ref{sec:power}. Write $g_i^{(\ell)}$ for the level-$\ell$ node of chain $i$. Take the classes $X=\{b_1,g_1^{(2)}\}$ and $X'=\{b_2,g_2^{(2)}\}$ with $\kappa=A$, $Y=\{g_1^{(1)},g_2^{(1)}\}$ with $\kappa=B$, and $Z=\{f,r_1\}$ with $\kappa=A$. All classes are homogeneous of size $2$, yet $G(\mathcal P)$ contains the cycle $X\to Y\to X$ (Figure~\ref{fig:cycle}): $b_1\in X$ is the child of $g_1^{(1)}\in Y$, which is the child of $g_1^{(2)}\in X$. No linearisation places $X$ and $Y$ contiguously. So homogeneity and sizes alone do not characterise computations.
\end{example}

\section{Elementary Properties}\label{sec:elementary}

\begin{proposition}[collapse]\label{prop:collapse}
For all $D$ and $k\ge1$: $L_\ast(D)=L_{\le k}(D)=L_{=1}(D)=L_{\ge1}(D)=L(\AD)$. Hence $\LM{\ast},\LM{\le k},\LM{=1},\LM{\ge1}$ all equal $\REC$, and one component suffices.
\end{proposition}
\begin{proof}
Each $L_M(D)\subseteq L(\AD)$, since the run of every computation is an accepting run of $\AD$ (proof of Lemma~\ref{lem:schedule}). Conversely let $\rho$ be an accepting run of $\AD$ on $t$. Choose $\kappa(p)$ with the used rule in $\Delta_{\kappa(p)}$ (possible as $\Delta(D)=\bigcup\Delta_i$), and rewrite in any bottom-up order. Decompose the component word into $|t|$ blocks of length $1$ (consecutive blocks may share a component, Remark~\ref{rem:next}); this satisfies $=1$, $\ge1$ and $\le k$, and $\ast$ has no condition. Taking one component, every NFTA is a CDTA.
\end{proof}

\begin{proposition}[shadow and monotonicity]\label{prop:mono}
For all $D$ and modes $M$: $L_M(D)\subseteq L(\AD)$. Moreover $L_{=k}(D)\subseteq L_{\ge k}(D)$, $L_{\ge k+1}(D)\subseteq L_{\ge k}(D)$ and $L_{=mk}(D)\subseteq L_{=k}(D)$ for $m\ge1$.
\end{proposition}
\begin{proof}
The first claim was shown above. A decomposition with all blocks of length exactly $k$ has all blocks of length $\ge k$; blocks of length $\ge k+1$ have length $\ge k$; a block of length $mk$ with constant component splits into $m$ consecutive blocks of length $k$ with the same component, which is again a legal decomposition by Remark~\ref{rem:next}.
\end{proof}

Consequently the corresponding inclusions hold between the classes: $\LM{=k}\subseteq\LM{\ge k}$, $\LM{\ge k+1}\subseteq\LM{\ge k}$, $\LM{=mk}\subseteq\LM{=k}$.

\begin{proposition}[size constraints, one component]\label{prop:size}
(1) For every $D$, $L_{=k}(D)\subseteq\Size_k$ and $L_{\ge k}(D)\subseteq\Bigk$.
(2) If $D$ has one component then $L_{=k}(D)=L(\AD)\cap\Size_k$, $L_{\ge k}(D)=L(\AD)\cap\Bigk$ and $L_t(D)=L(\AD)$. In particular $\LM{M}(1)\subseteq\REC$ for every $M$.
(3) $\LM{=k}(1)=\{L\in\REC: L\subseteq\Size_k\}$ and $\LM{\ge k}(1)=\{L\in\REC:L\subseteq\Bigk\}$.
\end{proposition}
\begin{proof}
(1) The block lengths sum to $|t|$; in $=k$ they equal $k$, in $\ge k$ there is at least one block of length $\ge k$. (2) The component word is $1^{|t|}$. For $=k$: if $t\in L(\AD)$ and $k\mid|t|$, split into $|t|/k$ blocks; the converse is (1). For $\ge k$ use one block of length $|t|\ge k$. For the $t$-mode the one-block decomposition has no non-final block, so maximality is vacuous. (3) If $L\in\REC$ and $L\subseteq\Size_k$, take $D$ with $\AD$ recognising $L$; then $L_{=k}(D)=L\cap\Size_k=L$. The converse is (2). The case of $\Bigk$ is identical.
\end{proof}

\paragraph{Consequence: two components are necessary.}
By Prop.~\ref{prop:size}(2), $\LM{M}(1)\subseteq\REC$ for every mode $M$, so a CDTA with one component never accepts a non-regular language, in any mode. Together with Thm~\ref{thm:main}, which gives a non-regular language with two components in the $=k$ and $\ge k$ modes, this shows that two components are necessary and sufficient to leave $\REC$ in these modes. In the other modes no number of components helps (Prop.~\ref{prop:collapse}).

\begin{proposition}[monadic trees]\label{prop:monadic}
Let $D$ be a CDTA and $M$ any mode. The set $L_M(D)\cap\{\text{monadic trees}\}$ is a regular language of monadic trees, that is, a regular word language.
\end{proposition}
\begin{proof}
On a monadic tree (symbols of rank $\le1$, one leaf) exactly one node is ready at each moment, so a computation processes the word from the leaf upwards. An NFA reads the word bottom-up and, at each letter, guesses a rule and a component for the step. It stores only finite information:
\begin{itemize}[nosep]
\item the current state $q\in Q$ at the top of the processed part;
\item the component $c$ of the current block;
\item a counter $\ell$ for the length of the current block. Only comparisons with $k$ matter, so the counter is capped at $k$: for $=k$ and $\le k$ it ranges over $\{1,\dots,k\}$ (a block that would exceed $k$ is rejected), and for $\ge k$ it is replaced by $\min(\ell,k)$.
\end{itemize}
Formally, for $M\in\{=k,\ge k,\le k\}$ the NFA $N_M$ has the states $(q,c,\ell)$ with $q\in Q$, $c\in[n]$ and $\ell\in\{1,\dots,k\}$, and the following transitions.
\begin{itemize}[nosep]
\item \emph{Start.} On the leaf symbol $a$, go to $(q',c',1)$ for every rule $a\to q'$ in $\Delta_{c'}$.
\item \emph{Continue the block.} On a unary symbol $a$, from $(q,c,\ell)$ go to $(q',c,\ell')$ for every rule $a(q)\to q'$ in $\Delta_c$, where $\ell'=\ell+1$ if $\ell<k$ for the modes $=k$ and $\le k$ (a block that would exceed $k$ is rejected), and $\ell'=\min(\ell+1,k)$ for the mode $\ge k$.
\item \emph{Open a new block.} On a unary symbol $a$, from $(q,c,\ell)$ with $\mathrm{Close}_M(\ell)$, go to $(q',c',1)$ for every rule $a(q)\to q'$ in $\Delta_{c'}$, where $c'$ is any component, possibly $c$.
\item \emph{Accept.} $(q,c,\ell)$ is final iff $q\in F$ and $\mathrm{Close}_M(\ell)$.
\end{itemize}
Here $\mathrm{Close}_{=k}(\ell)$ and $\mathrm{Close}_{\ge k}(\ell)$ mean $\ell=k$ (for $\ge k$ the counter is capped, so $\ell=k$ means that the block has length at least $k$), and $\mathrm{Close}_{\le k}(\ell)$ holds for every $\ell$. By construction $N_M$ accepts a word iff some computation has a block decomposition satisfying $M$; for $=1$ take $k=1$, where a block is always closed after one step. The NFA has at most $|Q|\cdot n\cdot k$ states.

For the $t$-mode the states are the pairs $(q,c)$. Start: on the leaf symbol $a$, go to $(q',c')$ for every rule $a\to q'$ in $\Delta_{c'}$. Continue or switch: on a unary symbol $a$, from $(q,c)$ go to $(q',c')$ for every rule $a(q)\to q'$ in $\Delta_{c'}$, subject to the condition that if $c'\ne c$ then $\Delta_c$ has no rule with left-hand side $a(q)$. Indeed, on a monadic tree the only ready node at that moment is the node labelled $a$, so the component $c$ is stuck exactly when $\Delta_c$ has no rule $a(q)\to q''$ for any state $q''$. The NFA reads the letter $a$ on the transition itself, so no lookahead is needed. The final states are the $(q,c)$ with $q\in F$. For $\ast$ the pairs $(q,c)$ suffice, without any condition on switching.

\emph{Correctness.} A monadic tree is read as the word $a_0a_1\cdots a_m$, with the leaf $a_0$ first. A run of the NFA on this word corresponds to a computation of $D$ on the tree: the $i$-th transition rewrites the node labelled $a_i$ with the rule used on that transition, in the component recorded in the state. The recorded counters are exactly the lengths of the current block, capped as described, so a run is accepting iff the block decomposition obtained by cutting at the transitions that open a new block satisfies the mode $M$. In the $t$-mode a switch from $c$ to $c'\ne c$ at the letter $a$ is allowed iff $\Delta_c$ has no rule $a(q)\to q''$, which is exactly the stuckness of $c$ in the configuration before that step; the last block carries no condition. Conversely, every computation with a decomposition satisfying $M$ gives an accepting run. Hence the NFA accepts exactly the words of $L_M(D)$ among the monadic trees.
\end{proof}

Thus all non-regularity must come from branching, as in the introduction.

\begin{example}\label{ex:onecomp}
Let $\Sigma=\{g^{(1)},a^{(0)}\}$ and $D$ have one component with rules $a\to q$, $g(q)\to q$, $F=\{q\}$. Then $L(\AD)=\{g^m(a)\}$ and $|g^m(a)|=m+1$. By Prop.~\ref{prop:size}: $L_{=2}(D)=\{g^m(a):m\text{ odd}\}$, $L_{=3}(D)=\{g^m(a):m\equiv2\bmod3\}$, $L_{\ge3}(D)=\{g^m(a):m\ge2\}$. All are regular.
\end{example}

\section{Expressive Power}\label{sec:power}

Fix $k\ge2$. Take symbols $b_1,\dots,b_k$ of rank $0$, $g_1,\dots,g_k$ of rank $1$, $f$ of rank $k$ and $r_1,\dots,r_{k-1}$ of rank $1$. Let
\[
L_k=\bigl\{\,r_1(r_2(\cdots r_{k-1}(f(g_1^n(b_1),\dots,g_k^n(b_k)))\cdots)) : n\ge0\,\bigr\}.
\]
\paragraph{Notation for Section~\ref{sec:power}.}
The following notions are kept apart throughout.
\begin{itemize}[nosep]
\item \textbf{Chain, length, number of nodes.} Chain $i$ is the path of nodes labelled $b_i,g_i$ below the $i$-th child of $f$. Its \emph{length} $n_i$ is the number of $g_i$-nodes. It has $n_i+1$ nodes, namely the leaf $b_i$ and the $n_i$ nodes $g_i$. In a tree of $L_k$ all lengths are equal to one $n$, and the tree has size $k(n+2)$.
\item \textbf{Level.} The \emph{level} of a chain node is its distance from the leaf: the leaf $b_i$ has level $0$, the $g_i$ directly above it has level $1$, and the top node of chain $i$ has level $n_i$. We write $g_i^{(\ell)}$ ($1\le\ell\le n_i$) for the node of level $\ell$ in chain $i$.
\item \textbf{Component of a node, component of a block.} $\kappa(x)$ is the component assigned to a node $x$ by a computation (Lemma~\ref{lem:schedule}), and $\kappa(\beta)$ is the component of a block $\beta$, the common value of $\kappa$ on $\beta$.
\item \textbf{Forced component.} For an integer $j$ let $\comp(j)=A$ if $j$ is even and $\comp(j)=B$ if $j$ is odd. It depends only on the parity of $j$. The construction forces $\kappa(g_i^{(\ell)})=\comp(\ell)$ for chain nodes and $\kappa(f)=\comp(n_1)$, where $n_1\equiv\cdots\equiv n_k\pmod 2$.
\item \textbf{Blocks.} In a computation the blocks are $\beta_0,\beta_1,\dots$ in order. The number of blocks before the last block $\beta$ is denoted $m$, so $\beta=\beta_m$. This $m$ has nothing to do with the size $|t|$.
\end{itemize}

\textbf{Notation table for Section~\ref{sec:power}.} The number of components of a CDTA is written $n$ in Sections~\ref{sec:model} and~\ref{sec:elementary} (and in Part~II) only. In Section~\ref{sec:power} there are two components, $A$ and $B$, so $n$ there always means a chain length.
\begin{center}\small
\begin{tabular}{>{\raggedright\arraybackslash}p{3.6cm}>{\raggedright\arraybackslash}p{10.4cm}}
\toprule
Symbol & Meaning\\
\midrule
$k\ge2$ & block-size parameter, and the number of chains\\
$b_i,g_i,f,r_j$ & symbols of rank $0,1,k$ and $1$ (leaf, chain, branching, wrapper)\\
$n_i$, $n$ & length of chain $i$ (number of $g_i$-nodes), and the common length\\
$\ell$ & level of a chain node (the leaf has level $0$); $g_i^{(\ell)}$ is the node of level $\ell$\\
$\sm0i,\sm1i,v_j$ & parity states of chain $i$, and spine states\\
$A,B$ & the two components\\
$\kappa(x),\kappa(\beta)$ & component of a node $x$, and of a block $\beta$\\
$\comp(j)$ & $A$ for even $j$, $B$ for odd $j$\\
$\beta_j$, $m$, $\beta=\beta_m$ & blocks; $m$ is the number of blocks before the last block\\
$\varepsilon_i$ & equals $1$ iff the last block contains the top node of chain $i$\\
$|t|$ & size of a tree (not related to $m$)\\
\bottomrule
\end{tabular}
\end{center}

The automaton $D_k$ indexes states by chain, so that the $i$-th child of $f$ is forced to be a chain over $b_i,g_i$. Its states are $Q=\{\sm0i,\sm1i:1\le i\le k\}\cup\{v_0,\dots,v_{k-1}\}$, the final set is $F=\{v_0\}$, and there are two components, whose rules are listed in Table~\ref{tab:Dk}.
\begin{table}[ht]
\centering
\caption{The complete transition relation of $D_k$, for $1\le i\le k$. A dash means that the component has no rule of that kind. The rules $r_j(v_j)\to v_{j-1}$ belong to both components.}\label{tab:Dk}
\begin{tabular}{lp{3.3cm}p{3.6cm}p{3.6cm}}
\toprule
Group & Rule kind & Component $A$ & Component $B$\\
\midrule
Leaf rules & leaf of chain $i$ & $b_i\to\sm0i$ & ---\\
Chain rules & even $\to$ odd level & --- & $g_i(\sm0i)\to\sm1i$\\
Chain rules & odd $\to$ even level & $g_i(\sm1i)\to\sm0i$ & ---\\
Rule at $f$ & even parity & $f(\sm01,\dots,\sm0k)\to v_{k-1}$ & ---\\
Rule at $f$ & odd parity & --- & $f(\sm11,\dots,\sm1k)\to v_{k-1}$\\
\textbf{Wrapper rules} & \textbf{for each $1\le j\le k-1$, in both components} & $\boldsymbol{r_j(v_j)\to v_{j-1}}$ & $\boldsymbol{r_j(v_j)\to v_{j-1}}$\\
\bottomrule
\end{tabular}
\end{table}

The rules $r_j(v_j)\to v_{j-1}$ are included in \emph{both} components. Component $A$ has $3k$ rules and $B$ has $2k$; the union $\Delta(D_k)$ has $4k+1$ distinct rules, because the $k-1$ spine rules are counted once.
A tree with all $k$ chains of length $n$ has size $k(n+2)$. (An earlier version used state names without the chain index; then a tree such as $r_1(f(g_2^n(b_1),g_1^n(b_2)))$ would also be accepted. The indexed version avoids this.)

\paragraph{Roles of the states.}
\begin{itemize}[nosep]
\item The superscript $i$ is the identity of the chain. It records that the subtree below is a chain over $b_i$ and $g_i$ only.
\item The subscript $0$ or $1$ is the parity of the number of $g_i$-nodes below. Components $A$ and $B$ flip it in opposite directions: $0\to1$ only in $B$, $1\to0$ only in $A$. So the level-$\ell$ node of every chain is forced into component $A$ for $\ell$ even and into $B$ for $\ell$ odd. This puts exactly one node of each chain into each block (Steps~2 and~3 of Theorem~\ref{thm:main}).
\item The states $v_j$ count down the spine. $f$ produces $v_{k-1}$, and $r_j$ consumes $v_j$ and produces $v_{j-1}$, so $r_{k-1}$ sits directly above $f$ and $r_1$ at the root, which carries the final state $v_0$.
\item The spine rules are in both components because the last block must contain $f$ and all $k-1$ spine nodes, $k$ nodes in total. Since $f$ lies in $A$ or $B$ according to the parity of $n$, the spine nodes must be able to join it in either component.
\end{itemize}

\paragraph{Why the indexing prevents cross-chain transitions.}
Every rule that touches a chain has the same superscript on its left and right sides: $b_i$ only produces $\sm0i$, and $g_i$ only consumes and produces states with superscript $i$. By induction from the leaves, a node labelled $b_i$ or $g_i$ can only carry a state with superscript $i$.
\begin{itemize}[nosep]
\item No mixed chains: a node $g_j$ above a subtree over $b_i$ with $i\ne j$ would need a child state with superscript $j$, but the child carries superscript $i$, so no rule applies.
\item No permuted children of $f$: the rules for $f$ require the $j$-th argument to have superscript $j$, so the $j$-th child of $f$ must be the top of a chain over $b_j$ and $g_j$. No rule mixes $\sm01$ with $\sm12$, so all chains also have the same parity.
\end{itemize}
Without the indices the states $s_0$ and $s_1$ would be shared by all chains, and $r_1(f(g_2^n(b_1),g_1^n(b_2)))$ would be accepted by $A_{D_2}$, and by $D_2$ in the $=2$ and $\ge2$ modes with exactly the same blocks. The indexing does not disturb the synchrony argument, because the component of a node depends only on its level and parity, not on its superscript.

\begin{figure}[ht]
\centering
\begin{tikzpicture}[x=1cm,y=1cm,
  nd/.style={circle,draw,thick,minimum size=0.8cm,inner sep=0pt,font=\small},
  ca/.style={fill=blue!15,draw=blue!70!black},
  cb/.style={fill=orange!20,draw=orange!80!black},
  cn/.style={fill=gray!25,draw=gray!70!black},
  te/.style={gray!70!black},
  lab/.style={anchor=west,font=\footnotesize,align=left}]
\draw[rounded corners=4pt,dashed,gray!70!black,fill=gray!8] (-1,4.55) rectangle (6.7,7.75);
\draw[rounded corners=4pt,dashed,gray!70!black,fill=gray!8] (-1,3.3) rectangle (6.7,4.3);
\draw[rounded corners=4pt,blue!70!black,fill=blue!5] (-1,1.9) rectangle (6.7,2.9);
\draw[rounded corners=4pt,orange!80!black,fill=orange!6] (-1,0.65) rectangle (6.7,1.65);
\draw[rounded corners=4pt,blue!70!black,fill=blue!5] (-1,-0.6) rectangle (6.7,0.4);
\node[nd,cn] (r1) at (2.8,7.2) {$r_1$};
\node[font=\large,gray!70!black] at (2.8,6.55) {$\vdots$};
\node[nd,cn] (rk) at (2.8,5.9) {$r_{k-1}$};
\node[nd,cn] (f)  at (2.8,5.0) {$f$};
\draw[te] (rk)--(f);
\foreach \x/\i in {0/1,1.6/2,5.6/k}{
  \node[nd,cn] (t\i) at (\x,3.8) {$g_{\i}$};
  \node[font=\large,gray!70!black] at (\x,3.0) {$\vdots$};
  \node[nd,ca] (a\i) at (\x,2.4) {$g_{\i}$};
  \node[nd,cb] (b\i) at (\x,1.15) {$g_{\i}$};
  \node[nd,ca] (c\i) at (\x,0) {$b_{\i}$};
  \draw[te] (a\i)--(b\i); \draw[te] (b\i)--(c\i);
  \draw[te] (f)--(t\i);
}
\foreach \y in {3.8,2.4,1.15,0}{\node[font=\large,gray!70!black] at (3.6,\y) {$\cdots$};}
\node[lab] at (6.95,6.15) {$\beta_{n+1}$: $f$ and the wrapper nodes\\ component $\mathrm{comp}(n)$, $k$ nodes};
\node[lab] at (6.95,3.8) {$\beta_n$: level $n$ of the $k$ chains\\ component $\mathrm{comp}(n)$, $k$ nodes};
\node[lab] at (6.95,2.4) {$\beta_2$: level $2$ of the $k$ chains\\ component $A$, $k$ nodes};
\node[lab] at (6.95,1.15) {$\beta_1$: level $1$ of the $k$ chains\\ component $B$, $k$ nodes};
\node[lab] at (6.95,-0.1) {$\beta_0$: the $k$ leaves\\ component $A$, $k$ nodes};
\end{tikzpicture}
\caption{Schematic of the computation of $D_k$ on a tree of $L_k$ with all chains of length $n$. Blue: component $A$; orange: component $B$; grey: nodes whose component depends on $n$. Each chain alternates between $A$ (even levels) and $B$ (odd levels). The $k$ chains meet in the common branching node $f$, above which the $k-1$ wrapper nodes $r_{k-1},\dots,r_1$ form a path. The blocks are horizontal: $\beta_\ell$ contains the level-$\ell$ node of every chain, and the last block $\beta_{n+1}$ contains $f$ and the wrapper nodes. The following examples are instances of this picture.}\label{fig:gen}
\end{figure}
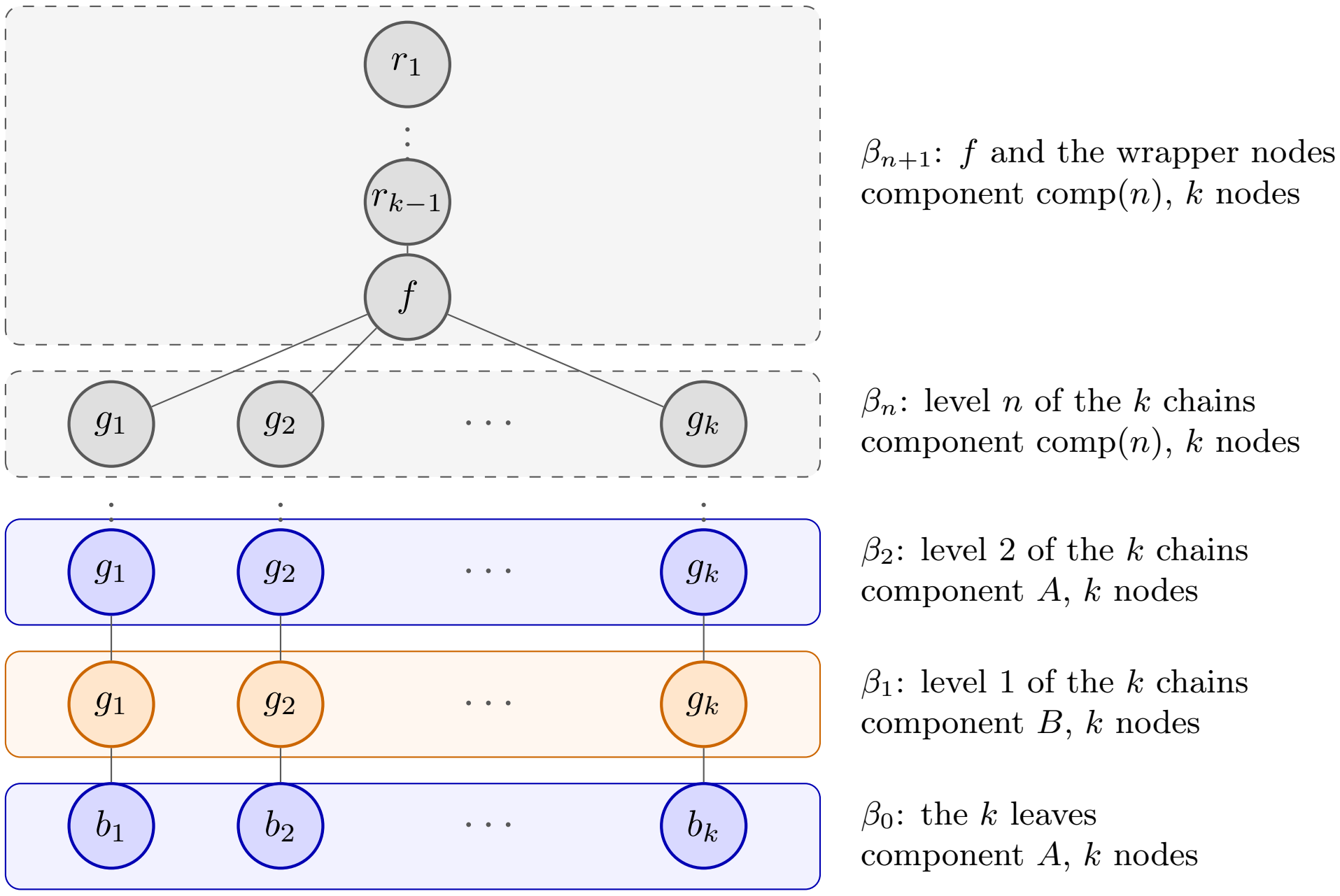

\begin{example}[$k=3$, $n=1$]\label{ex:k3}
Let $t=r_1(r_2(f(g_1(b_1),g_2(b_2),g_3(b_3))))$, of size $9$. The run is $b_i\mapsto\sm0i$, $g_i\mapsto\sm1i$, $f\mapsto v_2$, $r_2\mapsto v_1$, $r_1\mapsto v_0$. Take $C_1=\{b_1,b_2,b_3\}$ with $\kappa=A$, $C_2=\{g_1,g_2,g_3\}$ with $\kappa=B$ (the rule $g_i(\sm0i)\to\sm1i$ is only in $B$), and $C_3=\{f,r_2,r_1\}$ with $\kappa=B$ ($f(\sm11,\sm12,\sm13)\to v_2$ is only in $B$). All classes are homogeneous of size $3$, and $G(\mathcal P)$ is the path $C_1\to C_2\to C_3$. By Lemma~\ref{lem:schedule}, $t\in L_{=3}(D_3)$; the computation is $b_1,b_2,b_3\mid g_1,g_2,g_3\mid f,r_2,r_1$. The same partition shows $t\in L_{\ge3}(D_3)$. In Figure~\ref{fig:gen} this is the case $k=3$, $n=1$: the blocks are $\beta_0=C_1$, $\beta_1=C_2$ and $\beta_2=\beta_{n+1}=C_3$, and the last block uses $B$ because $n$ is odd.
\end{example}

\begin{example}[$k=2$, $n=2$]\label{ex:k2}
Let $t=r_1(f(g_1^2(b_1),g_2^2(b_2)))$, of size $8$. Levels: $b_i$ ($\ell=0$, component $A$), lower $g_i$ ($\ell=1$, $B$), upper $g_i$ ($\ell=2$, $A$). The four blocks are
\[
\{b_1,b_2\}_A\mid\{g_1^{(1)},g_2^{(1)}\}_B\mid\{g_1^{(2)},g_2^{(2)}\}_A\mid\{f,r_1\}_A,
\]
the last in $A$ because $n=2$ is even, so $f(\sm01,\sm02)\to v_1$ is used. The states along each chain are $s_0,s_1,s_0$. In Figure~\ref{fig:gen} this is the case $k=2$, $n=2$: the blocks are $\beta_0,\beta_1,\beta_2=\beta_n$ and $\beta_3=\beta_{n+1}$, and the last block uses $A$ because $n$ is even.
\end{example}

\begin{theorem}\label{thm:main}
For every $k\ge2$: $L_{=k}(D_k)=L_{\ge k}(D_k)=L_k$ and $L_k\notin\REC$. Hence $\LM{=k}(2)\not\subseteq\REC$ and $\LM{\ge k}(2)\not\subseteq\REC$, whereas $\LM{=k}(1),\LM{\ge k}(1)\subseteq\REC$.
\end{theorem}
\begin{proof}
We use the notation of the paragraph above. In particular, the length $n_i$ of chain $i$ is the number of $g_i$-nodes, so chain $i$ has $n_i+1$ nodes, at levels $\ell=0$ (the leaf $b_i$), $1,\dots,n_i$ counted from below. The nodes labelled $r_j$ are the \emph{$r$-nodes} (the wrapper nodes above $f$). We write $\comp(j)=A$ for $j$ even and $\comp(j)=B$ for $j$ odd, and $m$ for the number of blocks before the last block.

Three notions must be kept apart:
\begin{itemize}[nosep]
\item the \emph{state} carried by a node, assigned by an accepting run of the underlying automaton $A_{D_k}$;
\item the \emph{component} $\kappa(x)$ that rewrites the node $x$ in the computation;
\item the \emph{component of a block} $\kappa(\beta)$, the common value of $\kappa$ on the block $\beta$.
\end{itemize}
Claim~1 describes the states, Claim~2 derives $\kappa$ on the nodes from the states, and Claims~3 to~5 use that $\kappa(x)=\kappa(\beta)$ for every node $x$ of a block $\beta$. The claim numbers agree with the step numbers.

\emph{Step 1.} \textbf{Claim 1 (underlying language).} $L(A_{D_k})$ consists exactly of the trees
\[
r_1(\cdots r_{k-1}(f(g_1^{n_1}(b_1),\dots,g_k^{n_k}(b_k)))\cdots)
\]
with $n_1\equiv\cdots\equiv n_k\pmod2$. Hence $L_M(D_k)$ is contained in this set for every mode $M$ (Prop.~\ref{prop:mono}).

\emph{Proof.} Runs of $A_{D_k}$ are determined by the tree.
\begin{itemize}[nosep]
\item The $i$-th child of $f$ must carry a state with superscript $i$. A chain node labelled $b_i$ or $g_i$ can only carry a state with superscript $i$, because $b_i$ produces only $\sm0i$, and every rule $g_i(s)\to s'$ has both $s$ and $s'$ with superscript $i$. By induction from the leaves, a subtree rooted at a chain node is a chain over $b_i,g_i$ only, and the $i$-th child of $f$ is the top of chain $i$.
\item The subscript records parity. Each $g_i$ flips $\sm0i\leftrightarrow\sm1i$, so the top of chain $i$ carries $s^i_{n_i\bmod2}$. (The superscript is the chain's index, not its parity.)
\item The rules for $f$ require all $k$ arguments to have the same subscript. So $f$ can be applied only when $n_1\equiv\cdots\equiv n_k\pmod2$, and then it produces $v_{k-1}$.
\item The wrapper rules $r_{k-1},\dots,r_1$ turn $v_{k-1}$ into $v_{k-2},\dots,v_0$, and $v_0\in F$.\qedhere
\end{itemize}

\emph{Step 2.} \textbf{Claim 2 (forced components).} In every computation of $D_k$: (a) the node of level $\ell$ in chain $i$ carries the state $s^i_{\ell\bmod2}$ and is rewritten by the component $\comp(\ell)$; (b) $\kappa(f)=\comp(n_1)$; (c) each $r$-node may be rewritten by either component.

\emph{Proof.} The rule $b_i\to\sm0i$ lies only in $A$, $g_i(\sm0i)\to\sm1i$ only in $B$, and $g_i(\sm1i)\to\sm0i$ only in $A$.

(a) By induction on the level $\ell$. For $\ell=0$ the leaf $b_i$ carries $\sm0i$, and the only rule for $b_i$ lies in $A$, so $\kappa=A=\comp(0)$. Suppose the claim holds for level $\ell$. The node of level $\ell+1$ has the level-$\ell$ node as its only child, in state $s^i_{\ell\bmod2}$, so the rule applied is $g_i(s^i_{\ell\bmod2})\to s^i_{(\ell+1)\bmod2}$. If $\ell$ is even this is $g_i(\sm0i)\to\sm1i$, which lies only in $B$, and $\comp(\ell+1)=B$. If $\ell$ is odd it is $g_i(\sm1i)\to\sm0i$, which lies only in $A$, and $\comp(\ell+1)=A$.

(b) By Claim~1 all children of $f$ carry states with the same subscript, the common parity $p=n_1\bmod2$. The rule applied at $f$ is therefore $f(s_p^1,\dots,s_p^k)\to v_{k-1}$, which lies only in $A$ for $p=0$ and only in $B$ for $p=1$. This is a consequence of the accepting run of the underlying automaton, not of the block structure.

(c) The rules $r_j(v_j)\to v_{j-1}$ lie in both components. \qed

In particular consecutive levels of a chain use different components.

\emph{Step 3.} \textbf{Claim 3 (at most one node of each chain per block).} In a computation of $D_k$ in the $=k$ or $\ge k$ mode, no block contains two nodes of the same chain.

\emph{Proof.} Suppose two nodes $x$ and $x'$ of the same chain, at levels $\ell<\ell'$, lie in one block. By Claim~2, $\kappa(x)=\comp(\ell)$ and $\kappa(x')=\comp(\ell')$, and both equal the component of the block. Let $y$ be the node of level $\ell+1$ of that chain. There are two cases.
\begin{itemize}[nosep]
\item $\ell'=\ell+1$. Then $y=x'$ and $\kappa(x')=\comp(\ell+1)\ne\comp(\ell)=\kappa(x)$, contradicting that the block is component-homogeneous.
\item $\ell'>\ell+1$. A computation processes nodes bottom-up, so $y$, an ancestor of $x$ and a descendant of $x'$, is rewritten after $x$ and before $x'$. A block is a contiguous interval of the computation, so $y$ lies in the block too, and $\kappa(y)=\comp(\ell+1)\ne\comp(\ell)=\kappa(x)$, again a contradiction. \qed
\end{itemize}
\emph{Illustration.} The chain $b_i,g_i^{(1)},g_i^{(2)},g_i^{(3)}$ uses the components $A,B,A,B$. Even the two $A$-nodes $b_i$ and $g_i^{(2)}$ cannot share a block, since $g_i^{(1)}$ is rewritten between them and uses $B$.

\emph{Step 4.} \textbf{Claim 4 (the block of $f$ is the last).} In a computation of $D_k$ in the $=k$ or $\ge k$ mode, the block $\beta$ containing $f$ is the last block, it contains all $r$-nodes, and every earlier block consists of chain nodes only. In the $=k$ mode $\beta=\{f,r_{k-1},\dots,r_1\}$. In the $\ge k$ mode $\beta$ may contain in addition some chain tops, at most one per chain.

\emph{Proof.} The nodes of $t$ are of three kinds: chain nodes, the node $f$, and the $r$-nodes. Every chain node is a descendant of $f$, so it is rewritten before $f$; hence no chain node is rewritten after $f$. Every $r$-node is an ancestor of $f$, so it is rewritten after $f$. So everything rewritten after $f$ is an $r$-node. If $\beta$ were not the last block, a later block would therefore consist only of $r$-nodes. There are only $k-1$ of them, while every block has at least $k$ steps (exactly $k$ in the $=k$ mode). So $\beta$ is the last block: it contains $f$ and all $k-1$ $r$-nodes, and all earlier blocks contain only chain nodes. The two modes differ here:
\begin{itemize}[nosep]
\item $=k$: $|\beta|=k$ forces $\beta=\{f,r_{k-1},\dots,r_1\}$, so $\beta$ contains no chain node.
\item $\ge k$: $\beta$ may contain further chain nodes, and these are necessarily chain tops (level $n_i$). Indeed, if $\beta$ contained a chain node $x$ that is not a top, the next node of its chain would be rewritten between $x$ and $f$, hence lie in $\beta$, contradicting Claim~3. So $\beta$ contains at most one node of each chain, its top. \qed
\end{itemize}

\emph{Step 5.} \textbf{Claim 5 (synchronisation).} In a computation of $D_k$ on a tree $t$ in the $=k$ or $\ge k$ mode, all chains of $t$ have the same length: $n_1=\cdots=n_k$. This is the central synchronisation step.

\textbf{Counting diagram.} Before the parity argument, here is the count behind the equation $n_i=m+\varepsilon_i-1$. Each of the $m$ blocks before the last block contains exactly one node of every chain, and the last block contains the top node of chain $i$ exactly when $\varepsilon_i=1$. The diagram shows a mixed choice of the $\varepsilon_i$, which the parity argument will exclude.
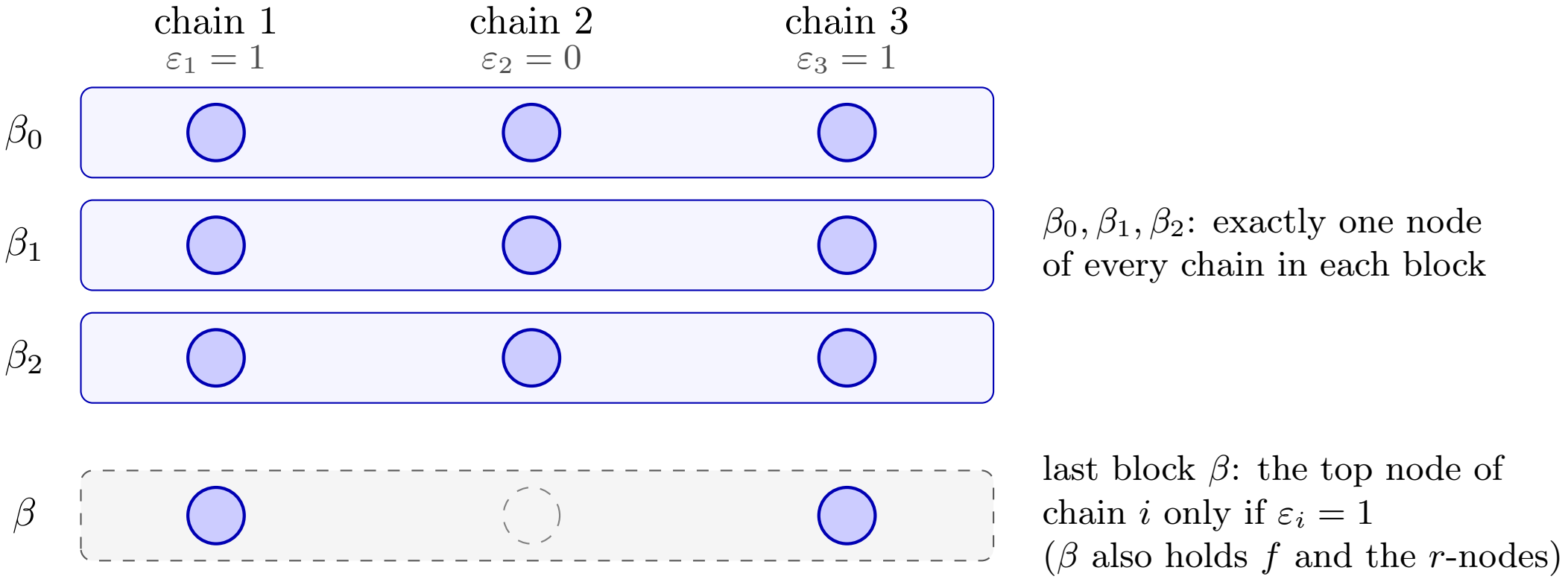
\begin{center}
\begin{tikzpicture}[x=1cm,y=1cm,
  nd/.style={circle,draw=blue!70!black,fill=blue!20,thick,minimum size=0.5cm,inner sep=0pt},
  hole/.style={circle,draw=gray,dashed,minimum size=0.5cm,inner sep=0pt},
  lab/.style={anchor=west,font=\footnotesize,align=left}]
\foreach \y/\n in {0/0,-1/1,-2/2}{
  \draw[rounded corners=3pt,blue!70!black,fill=blue!4] (-1.2,\y-0.4) rectangle (6.9,\y+0.4);
  \node[font=\small] at (-1.7,\y) {$\beta_\n$};
  \node[nd] at (0,\y) {}; \node[nd] at (2.8,\y) {}; \node[nd] at (5.6,\y) {};
}
\draw[rounded corners=3pt,dashed,gray!70!black,fill=gray!8] (-1.2,-3.8) rectangle (6.9,-3.0);
\node[font=\small] at (-1.7,-3.4) {$\beta$};
\node[nd] at (0,-3.4) {}; \node[hole] at (2.8,-3.4) {}; \node[nd] at (5.6,-3.4) {};
\node[font=\small] at (0,1) {chain 1};  \node[font=\footnotesize,gray!60!black] at (0,0.65) {$\varepsilon_1=1$};
\node[font=\small] at (2.8,1) {chain 2}; \node[font=\footnotesize,gray!60!black] at (2.8,0.65) {$\varepsilon_2=0$};
\node[font=\small] at (5.6,1) {chain 3}; \node[font=\footnotesize,gray!60!black] at (5.6,0.65) {$\varepsilon_3=1$};
\node[lab] at (7.2,-1) {$\beta_0,\beta_1,\beta_2$: exactly one node\\ of every chain in each block};
\node[lab] at (7.2,-3.4) {last block $\beta$: the top node of\\ chain $i$ only if $\varepsilon_i=1$\\ ($\beta$ also holds $f$ and the $r$-nodes)};
\node[font=\small,anchor=west] at (-1.7,-4.4) {Chain $i$ has $m+\varepsilon_i$ nodes, and also $n_i+1$ nodes, so $n_i=m+\varepsilon_i-1$.};
\node[font=\footnotesize,gray!60!black,anchor=west] at (-1.7,-4.9) {Here $m=3$ and $n=(3,2,3)$. Such a mixed picture is excluded by the parity argument.};
\end{tikzpicture}
\end{center}

\emph{Proof.} Let $\beta_0,\dots,\beta_{m-1}$ be the blocks before the last block $\beta=\beta_m$, so that $m$ is their number. By Claim~4 each of them contains only chain nodes, by Claim~3 at most one per chain, and by the size condition at least $k$. There are $k$ chains, so each $\beta_j$ contains exactly one node of every chain. Let $\varepsilon_i\in\{0,1\}$ record whether $\beta$ contains a node of chain $i$ (necessarily its top). Chain $i$ then has $m+\varepsilon_i$ nodes (see the counting diagram above). It also has $n_i+1$ nodes, so
\[
n_i=m+\varepsilon_i-1 .
\]
Reducing modulo $2$ gives
\[
n_i\equiv m+\varepsilon_i-1\pmod 2 .
\]
By Claim~1 all $n_i$ have the same parity, so the right-hand sides agree for all $i$, that is, $\varepsilon_i\equiv\varepsilon_1\pmod2$ for every $i$. Since $\varepsilon_i$ and $\varepsilon_1$ lie in $\{0,1\}$, this gives $\varepsilon_i=\varepsilon_1$ for every $i$. Substituting into the first display,
\[
n_1=n_2=\cdots=n_k .
\]
In the $=k$ mode already $\varepsilon_i=0$ for all $i$ by Claim~4, so the parity calculation is not needed there. \qed

By Claims~1 and~5, $L_{=k}(D_k)\cup L_{\ge k}(D_k)\subseteq L_k$.

\emph{Step 6.} \textbf{Claim 6 (equal chains are accepted).} Every $t\in L_k$ lies in $L_{=k}(D_k)\cap L_{\ge k}(D_k)$.

\emph{Proof.} Let $t\in L_k$ with $n_1=\cdots=n_k=n$. The following blocks, in this order, form a computation (Figure~\ref{fig:gen}):
\begin{center}\upshape\small
\begin{tabular}{llcc}
\toprule
Block & Nodes & Component & Size\\
\midrule
$\beta_\ell$, for $0\le\ell\le n$ & the level-$\ell$ nodes of all $k$ chains & $\comp(\ell)$ & $k$\\
$\beta_{n+1}$ & $f,r_{k-1},\dots,r_1$, rewritten in this order & $\comp(n)$ & $1+(k-1)=k$\\
\bottomrule
\end{tabular}
\end{center}
Here $m=n+1$ blocks precede the last block $\beta_{n+1}$. The five conditions hold:
\begin{enumerate}[nosep]
\item Every node is processed after its children: level $\ell+1$ comes after level $\ell$, $f$ after all chain tops (level $n$), and $r_{k-1},\dots,r_1$ after $f$ in this order.
\item Every level block uses a single component: the nodes of $\beta_\ell$ all have level $\ell$ and use rules of $\comp(\ell)$ (Claim~2).
\item The final block uses a single component: the rule for $f$ lies in $\comp(n)$ and the $r$-rules lie in both components, so all of $\beta_{n+1}$ can use $\comp(n)$, which is also the component of $\beta_n$. Two consecutive blocks thus share a component, as Remark~\ref{rem:next} allows.
\item Every block has exactly $k$ steps, as the table shows.
\item The quotient graph is acyclic: the children of the nodes of $\beta_\ell$ lie in $\beta_{\ell-1}$ for $1\le\ell\le n$, the children of $f$ (the chain tops) lie in $\beta_n$, and the children of the $r$-nodes lie in $\beta_{n+1}$ itself. So the only edges are $\beta_{\ell-1}\to\beta_\ell$ for $1\le\ell\le n+1$, and the quotient is the path $\beta_0\to\beta_1\to\cdots\to\beta_{n+1}$.
\end{enumerate}
By Lemma~\ref{lem:schedule}, $t\in L_{=k}(D_k)$, and $t\in L_{\ge k}(D_k)$ by Prop.~\ref{prop:mono}. \qed

By Claims~1, 5 and~6, $L_{=k}(D_k)=L_{\ge k}(D_k)=L_k$.

\emph{Step 7.} \textbf{Claim 7 (non-regularity).} There is no NFTA $A$ with $L(A)=L_k$.

\emph{Proof.} Suppose $L(A)=L_k$ for an NFTA $A$ with $N$ states, and take $t\in L_k$ with $n=N$.
\begin{enumerate}[nosep]
\item \emph{Choice of the path.} Consider the path consisting of the $N+1$ nodes of chain~1, at levels $0,1,\dots,N$. This is only the chain, not the whole path to the root, which would also contain $f$ and the wrapper nodes.
\item \emph{Pigeonhole.} The path has more than $N$ nodes, so Lemma~\ref{lem:pump} gives two of its nodes, $p$ above $p'$, carrying the same state in an accepting run of $A$, with $t[p\leftarrow t|_{p'}]\in L(A)$. Both nodes lie on chain~1, and $p'$ is below $p$, at a level difference $d\ge1$.
\item \emph{The replacement is a tree.} The subtree of $t$ at $p$ is replaced by the subtree of $t$ at $p'$. Both are trees over $\Sigma$, so the result is a ranked tree, and the nodes above $p$ (the rest of chain~1, $f$ and the wrapper nodes) keep their labels and arities.
\item \emph{Its shape.} The replacement removes the $d$ nodes of chain~1 at the levels strictly above $p'$ up to and including $p$. So chain~1 has length $N-d$, while chains $2,\dots,k$ are unchanged and still have length $N$.
\item \emph{Contradiction.} The chains of the new tree do not all have the same length, so it is not in $L_k$. But it is in $L(A)=L_k$. \qed
\end{enumerate}

\emph{Step 8.} $\LM{M}(1)\subseteq\REC$ by Prop.~\ref{prop:size}. Together with Claims~1 to~7, this proves the theorem.
\end{proof}

\begin{example}[unequal chains are rejected, $k=2$]\label{ex:unequal}
Let $t=r_1(f(g_1(b_1),g_2^3(b_2)))$, of size $8$. The chains have lengths $1$ and $3$ of equal parity, so $t\in L(A_{D_2})$ and $t$ is accepted in the $\ast$-mode. It is shown that $t\notin L_{=2}(D_2)\cup L_{\ge2}(D_2)$. (i) Initially only $b_1,b_2$ are enabled, both in $A$, so the first block is exactly these two nodes. (ii) Now the level-1 nodes of both chains are the only enabled steps, both in $B$ (the next node of chain 2 is in $A$), so the second block contains both. (iii) Chain 1 is finished. The only enabled step is the level-2 node of chain 2, in $A$; $f$ needs chain 2 completely evaluated, and the level-3 node is in $B$. A block of at least two $A$-steps cannot be formed. The computation is blocked, as in Step~5 of the proof. The obstruction is that, once chain~1 has finished, only chain~2 can move, and its remaining nodes use the components $A$ and $B$ alternately, so no component-homogeneous block of at least two steps can be formed. (The tree with chains over swapped indices is already rejected by $A_{D_2}$, by Step 1.)
\end{example}

\begin{proposition}[$t$-mode]\label{prop:tmode}
$\LM{t}(1)=\REC$ and $\REC\subseteq\LM{t}(2)$. Whether $\LM{t}(2)\supsetneq\REC$, and hence whether $\LM{t}\supsetneq\REC$, is open (Problem~\ref{prob:t}).
\end{proposition}
\begin{proof}
$\LM{t}(1)=\REC$ by Prop.~\ref{prop:size}(2) and Prop.~\ref{prop:collapse}; adding an empty component gives $\LM{t}(1)\subseteq\LM{t}(2)$.
\end{proof}

\begin{example}[$D_2$ in the $t$-mode]\label{ex:tD2}
Run $D_2$ in the $t$-mode on $t=r_1(f(g_1(b_1),g_2^3(b_2)))$ of Example~\ref{ex:unequal}. The component word is $AABBABBB$. It is cut into the maximal runs $AA\mid BB\mid A\mid BBB$, which are the blocks of the $t$-mode. The configurations are:
\begin{center}\upshape\small
\begin{tabular}{@{}clp{2.4cm}p{4.6cm}p{4.2cm}@{}}
\toprule
Block & Comp. & Nodes rewritten & Configuration afterwards & Why the block ends\\
\midrule
1 & $A$ & $b_1,b_2$ & $r_1(f(g_1(\sm01),g_2(g_2(g_2(\sm02)))))$ & $A$ needs $s_1$ below $g_1$ and $g_2$: $A$ is stuck\\
2 & $B$ & $g_1,g_2^{(1)}$ & $r_1(f(\sm11,g_2(g_2(\sm12))))$ & $B$ needs $s_0$ below $g_2$, and $f$ is not ready: $B$ is stuck\\
3 & $A$ & $g_2^{(2)}$ & $r_1(f(\sm11,g_2(\sm02)))$ & $A$ needs $s_1$ below $g_2$: $A$ is stuck\\
4 & $B$ & $g_2^{(3)},f,r_1$ & $v_0$ & last block, no condition\\
\bottomrule
\end{tabular}
\end{center}
In the last block the level-$3$ node gets $\sm12$, both children of $f$ are then in state $s_1$, so $f(\sm11,\sm12)\to v_1$ and $r_1(v_1)\to v_0$ are applicable in $B$, and $t$ is accepted. So $L_t(D_2)$ contains trees with unequal chains, and $D_2$ does not witness non-regularity in the $t$-mode. In this run a finished branch simply waits while another branch moves alone, whereas for $=k$ and $\ge k$ such waiting leaves a block short of steps. The example shows only that this particular construction does not separate the $t$-mode from $\REC$. It does not establish a general limitation of the $t$-mode, since other automata might use stuckness differently (Problem~\ref{prob:t}).
\end{example}

\paragraph{What is proved, what follows from the schedule lemma, and what is unknown.}
Three levels must be kept apart.

\emph{Proved for the particular automaton $D_2$ (Example~\ref{ex:tD2}).} The tree $t=r_1(f(g_1(b_1),g_2^3(b_2)))$ with unequal chains is accepted by $D_2$ in the $t$-mode. Hence $D_2$ does not accept $L_2$ in the $t$-mode. This is a statement about $D_2$. It does not by itself show that $L_t(D_2)$ is regular or non-regular.

\emph{What the ideal-chain characterisation (Lemma~\ref{lem:tschedule}) gives in general.} In the $t$-mode block boundaries are decided by stuckness at the frontier, not by a block size. Compare this with the premises of the synchronisation argument for $=k$ and $\ge k$. Claims~1 to~3 concern the states, the forced components and homogeneous contiguous blocks, and they hold for computations of $D_k$ in any mode, so at most one node of a chain lies in a block also in the $t$-mode. Claims~4 and~5, however, use the lower bound $k$ on the block size: that the block of $f$ is the last, and that every block before it holds exactly one node of every chain. In the $t$-mode blocks may be shorter, and Example~\ref{ex:tD2} has a block with a single node (block~3). So the counting step has no analogue. What replaces it is a local condition: a component may hand over only when no frontier node has a rule of that component. A subtree that is complete but whose parent still waits for a sibling contributes no frontier node, so a waiting branch is invisible to this condition. The other branch simply moves on, alternating the components, and no stuck component stops it. This is why the lockstep that $D_k$ enforces while both chains are active (blocks~1 and~2 of Example~\ref{ex:tD2} process both chains together) breaks down as soon as one chain is finished.

\emph{What remains unknown.} Whether some other CDTA in the $t$-mode accepts a non-regular language is open (Problem~\ref{prob:t}), already for two components. The observation above explains why the argument for $=k$ and $\ge k$ does not adapt directly. It is not a proof of any limitation of the $t$-mode: other automata might use stuckness differently, for example through rules whose applicability keeps a component from being stuck at a moment that depends on the progress of several branches. We know neither a construction of this kind nor a proof that $\LM{t}=\REC$. In particular Example~\ref{ex:tD2} must not be read as evidence that the $t$-mode is regular.

\begin{proposition}[inclusion structure]\label{prop:inclusions}
Let $k,k'\ge2$. All classes are taken over all ranked alphabets (each with $\Sigma_0\ne\emptyset$), and an inclusion of classes means that every language of the first class, over any alphabet $\Sigma$, also belongs to the second class over the same $\Sigma$. Then:
\begin{enumerate}[label=(\alph*),nosep]
\item $\LM{=k}\not\subseteq\REC$ and $\LM{\ge k}\not\subseteq\REC$, but $\REC\not\subseteq\LM{=k}$ and $\REC\not\subseteq\LM{\ge k}$; so each is incomparable with $\REC=\LM{=1}$. In particular $\LM{=k}\ne\LM{=1}$, which contradicts the conjectures of \cite{KR13} as transferred to the present semantics.
\item $\LM{=k}\subseteq\LM{=k'}$ iff $k'$ divides $k$.
\item $\LM{=k}\subseteq\LM{\ge k'}$ iff $k'\le k$, and $\LM{\ge k}\subseteq\LM{\ge k'}$ iff $k'\le k$. In particular $\LM{\ge k+1}\subsetneq\LM{\ge k}$.
\item $\LM{\ge k}\not\subseteq\LM{=k'}$.
\item $\LM{=k}(1)\subsetneq\LM{=k}(2)$ and $\LM{\ge k}(1)\subsetneq\LM{\ge k}(2)$.
\end{enumerate}
\end{proposition}
\begin{proof}
(a) Two different arguments are needed, one for each direction. $\REC\not\subseteq\mathcal L$ (size-based): for $a\in\Sigma_0$ the language $\{a\}$ is regular, but its only tree has size $1<k$, so it lies in neither class (Prop.~\ref{prop:size}(1)). $\mathcal L\not\subseteq\REC$ (non-regularity-based): by Thm~\ref{thm:main} both classes contain the non-regular language $L_k$. This direction cannot come from sizes, and it needs two components, since $\LM{=k}(1)$ and $\LM{\ge k}(1)$ lie inside $\REC$ (Prop.~\ref{prop:size}). (b) ``If'' is Prop.~\ref{prop:mono} with $m=k/k'$. ``Only if'': let $t_k$ be a chain of size $k$; $\{t_k\}\subseteq\Size_k$ is regular, hence in $\LM{=k}(1)$ by Prop.~\ref{prop:size}(3); it is not in $\LM{=k'}$ when $k'$ does not divide $k$, by Prop.~\ref{prop:size}(1). (c) ``If'' is Prop.~\ref{prop:mono}. ``Only if'': $\{t_k\}$ lies in $\LM{=k}(1)$ and in $\LM{\ge k}(1)$, but not in $\LM{\ge k'}$ for $k'>k$, since $|t_k|=k<k'$. (d) Take a chain $t$ of size $k'k+1$; then $\{t\}\subseteq\Bigk$ is regular, so lies in $\LM{\ge k}(1)$, but $k'$ does not divide $|t|$, so $\{t\}\notin\LM{=k'}$. (e) Adding an empty component gives $\LM{M}(1)\subseteq\LM{M}(2)$; strictness holds as $L_k\in\LM{M}(2)\setminus\REC$ for $M\in\{=k,\ge k\}$, and $\LM{M}(1)\subseteq\REC$.
\end{proof}

Thus all inclusions between the classes $\LM{=k}$, $\LM{\ge k}$ ($k\ge2$) and $\REC$ are decided. What is open is the structure in the number of components beyond two (Problem~\ref{prob:hier}).

\paragraph{Why singleton trees suffice.}
To show that a class $\mathcal A$ is not contained in a class $\mathcal B$ it is enough to exhibit one language in $\mathcal A$ that is not in $\mathcal B$, and a singleton $\{t\}$ is the cheapest candidate: it is regular, so it lies in a one-component class whenever the size condition allows (Prop.~\ref{prop:size}(3)). What separates the classes is exactly the set of tree sizes. Every language of $\LM{=k'}$, with any number of components, contains only trees of size divisible by $k'$, and every language of $\LM{\ge k'}$ only trees of size at least $k'$ (Prop.~\ref{prop:size}(1)). For a chain $t_m$ of size $m$, over the alphabet $\{g,a\}$ with $g$ of rank $1$ and $a$ of rank $0$, Props.~\ref{prop:size}(1) and~\ref{prop:size}(3) therefore give an exact membership table:
\[
\{t_m\}\in\LM{=k}\iff k\mid m,\qquad \{t_m\}\in\LM{\ge k}\iff m\ge k .
\]
Each non-inclusion in Prop.~\ref{prop:inclusions} is read off this table by choosing $m$: $m=k$ for (b) and (c), and $m=k'k+1$ for (d). The inclusions in the other direction do not use sizes at all: they come from Prop.~\ref{prop:mono}, which compares one automaton in two modes. Because (1) holds for every number of components and (3) is available with one component, the membership of $\{t_m\}$ in $\LM{=k}$ or $\LM{\ge k}$ does not depend on the number of components. This is why a single singleton separates the classes however many components are allowed. The classes are taken over all ranked alphabets, and the witnesses live over the alphabet $\{g,a\}$. For a fixed alphabet that contains a symbol of rank $1$ and one of rank $0$ the same chains exist, so the non-inclusions hold there as well; for other alphabets the available tree sizes are restricted and the picture can change.

\begin{corollary}[divisibility characterisation]\label{cor:divis}
For $k,k'\ge2$,
\[
\LM{=k}\subseteq\LM{=k'}\iff k'\mid k .
\]
Consequently $\LM{=k}=\LM{=k'}$ iff $k=k'$; if $k'$ divides $k$ and $k'\ne k$ the inclusion is strict; and $\LM{=k}$, $\LM{=k'}$ are incomparable iff neither of $k,k'$ divides the other (for example $\LM{=2}$ and $\LM{=3}$, or $\LM{=4}$ and $\LM{=6}$).
\end{corollary}
\begin{proof}
The equivalence is Prop.~\ref{prop:inclusions}(b). If $k'$ divides $k$ and $k'\ne k$ then $k'<k$, so $k$ does not divide $k'$ and the reverse inclusion fails by the equivalence; this gives strictness, and equality only for $k=k'$. If neither divides the other, both inclusions fail by the equivalence.
\end{proof}

\begin{figure}[ht]
\centering
\begin{tikzpicture}[
  cls/.style={draw,rounded corners=3pt,minimum width=1.7cm,minimum height=0.8cm,inner sep=2pt},
  shd/.style={cls,fill=blue!10,draw=blue!60!black,thick},
  ar/.style={-{Stealth[length=2.2mm]},gray!70!black}]
\node[shd] (g6) at (0,2.2) {$\LM{\ge6}$};
\node[shd] (g4) at (3,2.2) {$\LM{\ge4}$};
\node[shd] (g3) at (6,2.2) {$\LM{\ge3}$};
\node[shd] (g2) at (9,2.2) {$\LM{\ge2}$};
\node[cls] (e6) at (0,0) {$\LM{=6}$};
\node[cls] (e4) at (3,0) {$\LM{=4}$};
\node[cls] (e3) at (6,0) {$\LM{=3}$};
\node[cls] (e2) at (9,0) {$\LM{=2}$};
\draw[ar] (g6)--(g4); \draw[ar] (g4)--(g3); \draw[ar] (g3)--(g2);
\draw[ar] (e6)--(g6); \draw[ar] (e4)--(g4); \draw[ar] (e3)--(g3); \draw[ar] (e2)--(g2);
\draw[ar] (e6.south) .. controls +(0,-1.1) and +(0,-1.1) .. (e3.south);
\draw[ar] (e4.south) .. controls +(0,-1.1) and +(0,-1.1) .. (e2.south);
\draw[ar] (e6.south) .. controls +(0,-1.9) and +(0,-1.9) .. (e2.south);
\node[font=\small,gray!60!black] at (4.5,3.1) {$\LM{\ge k}\subseteq\LM{\ge k'}$ exactly when $k'\le k$};
\draw[dotted,thick,black] (e6.east)--(e4.west);
\draw[dotted,thick,black] (e4.east)--(e3.west);
\draw[dotted,thick,black] (e3.east)--(e2.west);
\node[font=\small,gray!60!black] at (4.5,-2.35) {$\LM{=k}\subseteq\LM{=k'}$ exactly when $k'$ divides $k$};
\node[cls,dashed,minimum width=6.4cm] at (4.5,-3.3) {$\REC$: incomparable with all eight classes};
\end{tikzpicture}
\caption{Inclusion structure for $k\in\{2,3,4,6\}$. Plain boxes are the $=k$ classes, shaded boxes the $\ge k$ classes. An arrow means strict inclusion; only covering inclusions are drawn, the others follow by chaining arrows. Two classes joined by no path of arrows are incomparable; dotted lines mark some incomparable pairs. $\REC$ (dashed box) is incomparable with all eight classes but not disjoint from them.}\label{fig:incl}
\end{figure}
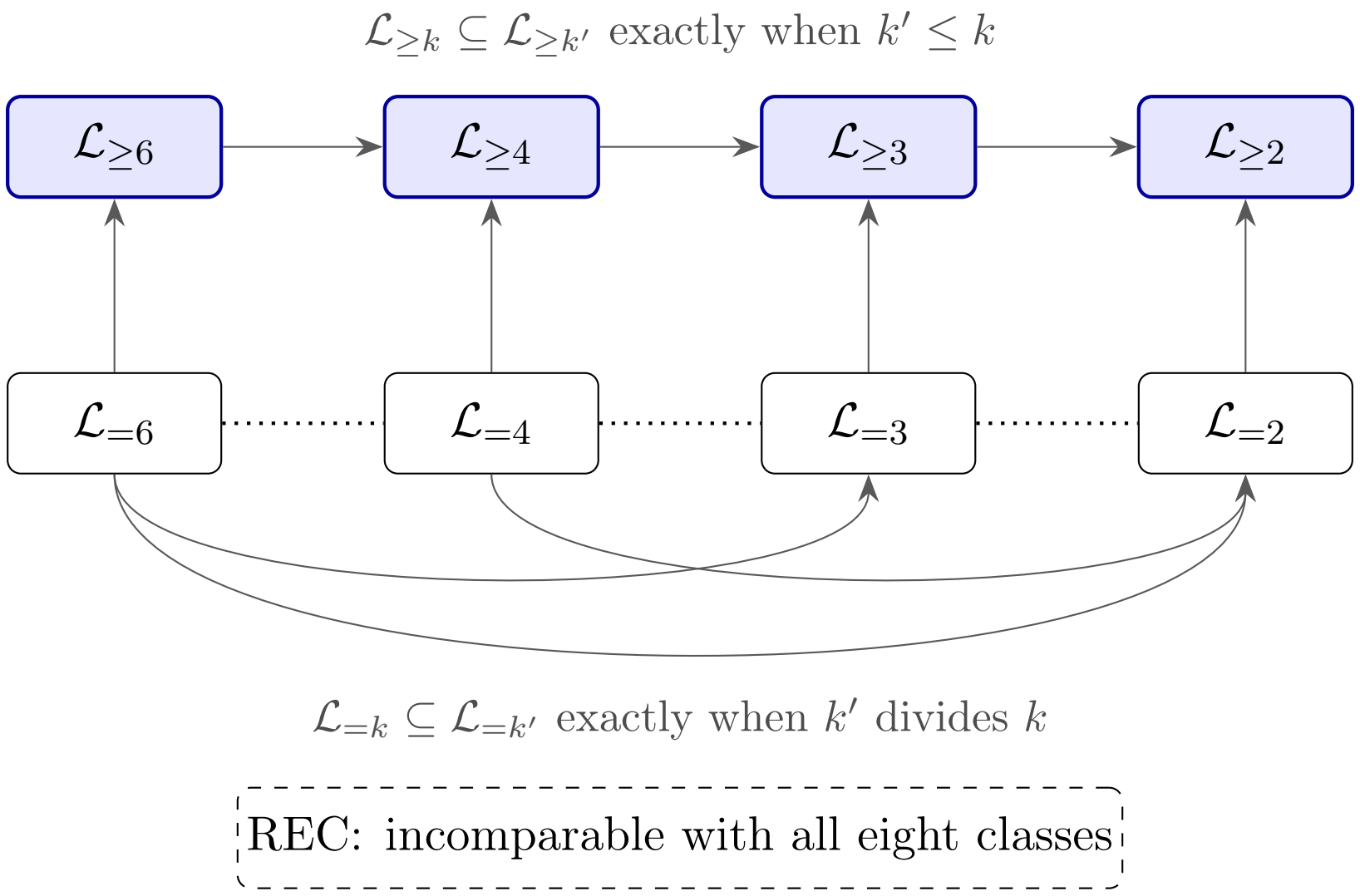

Figure~\ref{fig:incl} shows the structure for $k\in\{2,3,4,6\}$, which contains a prime, a prime power and a composite. For instance $\LM{=6}\subseteq\LM{\ge3}$ follows via $\LM{\ge6}\subseteq\LM{\ge4}\subseteq\LM{\ge3}$, while $\LM{=2}$ and $\LM{=3}$, $\LM{=4}$ and $\LM{\ge6}$, or $\LM{\ge3}$ and $\LM{=2}$ are incomparable.

\paragraph{Summary of the inclusions.}
For $k,k'\ge2$, with classes over all ranked alphabets with $\Sigma_0\ne\emptyset$:
\begin{center}\upshape
\begin{tabular}{ll}
\toprule
Inclusion & Holds if and only if\\
\midrule
$\LM{=k}\subseteq\LM{=k'}$ & $k'$ divides $k$\\
$\LM{=k}\subseteq\LM{\ge k'}$ & $k'\le k$\\
$\LM{\ge k}\subseteq\LM{\ge k'}$ & $k'\le k$\\
$\LM{\ge k}\subseteq\LM{=k'}$ & never, for all $k,k'\ge2$\\
$\LM{=k}\subseteq\REC$, and $\LM{\ge k}\subseteq\REC$ & never\\
$\REC\subseteq\LM{=k}$, and $\REC\subseteq\LM{\ge k}$ & never\\
\bottomrule
\end{tabular}
\end{center}
The first three lines are Prop.~\ref{prop:inclusions}(b) and~(c) and Cor.~\ref{cor:divis}. The non-inclusion $\LM{\ge k}\not\subseteq\LM{=k'}$ is stated separately in the fourth line: it holds for every pair $k,k'\ge2$ (Prop.~\ref{prop:inclusions}(d)). The last two lines say that $\REC$ and each of $\LM{=k}$, $\LM{\ge k}$ are incomparable (Prop.~\ref{prop:inclusions}(a)).

\paragraph{Strictness versus incomparability.}
For two distinct classes of this family there are exactly two possibilities: one is strictly contained in the other, or they are incomparable. Equality occurs only for the same mode and the same $k$. Every inclusion in Prop.~\ref{prop:inclusions} is strict, because the reverse direction fails by the size table (for instance $\LM{\ge k+1}\subsetneq\LM{\ge k}$ and $\LM{=k}\subsetneq\LM{\ge k}$). The relation with $\REC$ is of a different nature: $\REC$ is incomparable with every class of the family, but it is not disjoint from them, because $\LM{=k}(1)$ and $\LM{\ge k}(1)$ consist of regular languages (Prop.~\ref{prop:size}(3)); for example $\{t_k\}$ lies in $\REC$ and in both classes. The two failed inclusions have different causes: $\LM{}\not\subseteq\REC$ needs non-regularity and hence two components (Thm~\ref{thm:main}), whereas $\REC\not\subseteq\LM{}$ is again a size phenomenon, since the language $\{a\}$ contains a tree of size $1<k$.


\section{Open Problems}\label{sec:open}

The open problems of this paper are grouped by the mathematical question they address. The most fundamental questions are Problem~\ref{prob:t} (does the $t$-mode exceed $\REC$?) and Problem~\ref{prob:hier} (the hierarchy in the number of components). The others concern related formalisms and variants of the model. 

\subsection*{Expressive power of the $t$-mode}
\begin{problem}\label{prob:t}
Is $\LM{t}\supsetneq\REC$? Example~\ref{ex:tD2} shows only that the construction $D_k$ does not work in this mode; we have no proof either way, and the question is open even for two components. Lemma~\ref{lem:tschedule} gives a schedule characterisation of the $t$-mode, and the one-component and monadic cases are regular (Props.~\ref{prop:size} and~\ref{prop:monadic}), so the case of two components is the natural first step.
\end{problem}

\subsection*{Hierarchy in the number of components}
\begin{problem}\label{prob:hier}
Is $\LM{=k}(n)\subsetneq\LM{=k}(n+1)$ for every $n\ge2$, and likewise for $\LM{\ge k}$? Does the hierarchy perhaps collapse at some level, for example $\LM{=k}(2)=\LM{=k}(n)$ for all $n\ge2$? The inclusion $\LM{M}(n)\subseteq\LM{M}(n+1)$ is trivial (add an empty component), and the paper proves a strict increase only from one component to two (Prop.~\ref{prop:inclusions}(e)).
\end{problem}
The two-component construction does not give strictness for $n\ge2$, for three reasons. First, the step from one to two components uses a \emph{regularity barrier}: every one-component language is regular (Prop.~\ref{prop:size}), whereas $L_k$ is not (Thm~\ref{thm:main}). For $n\ge2$ there is no such barrier, since $\LM{M}(n)$ already contains non-regular languages, so a separating language for $n$ versus $n+1$ components needs a lower-bound technique that counts components. Second, the non-regularity argument (Step~7 of the proof of Thm~\ref{thm:main}, by pumping) is blind to the number of components. Third, $D_k$ uses its two components only as two alternating colours: Steps~2 and~3 need $\comp(\ell+1)\ne\comp(\ell)$ along a chain, and two colours already achieve this. A separation would need a family forcing $n+1$ pairwise different component assignments together with an argument that $n$ components cannot simulate them, and we have neither.

\subsection*{Relationships with other tree-automata formalisms}
\begin{problem}\label{prob:place}
Compare $\LM{=k}$ and $\LM{\ge k}$ with tree automata with global equality constraints \cite{FTT08}, MSO with cardinality constraints \cite{KR03} and Presburger tree automata \cite{SSMH04}. Three precise questions: (a) \emph{Translation}: is every language of $\LM{=k}$ (resp.\ $\LM{\ge k}$) accepted by an automaton or defined by a formula of the formalism, by an effective translation of CDTA into it? Such a translation would transfer whatever decidability results are known for the target. (b) \emph{Separation}: or is there an explicit language of $\LM{=k}$ that the formalism cannot define, because it compares subtrees or counts while blocks constrain the schedule of the evaluation? (c) \emph{Converse}: which languages of the formalism that express equal lengths or equal counts lie in $\LM{=k}$? 
\end{problem}

\subsection*{The strict-switch variant of the model}
\begin{problem}\label{prob:strict}
What changes if control must move to a different component after every block (the model of \cite{KR13})? In particular, do $\le k$, $=1$ and $\ge1$ still collapse to $\ast$, and do Thm~\ref{thm:main} and Prop.~\ref{prop:inclusions} survive?
\end{problem}

\subsection*{Other automaton models}
\begin{problem}\label{prob:xml}
Distributed versions of top-down and tree-walking automata and of automata on variable-arity trees, with applications to XML schemas \cite{MMLK05}.
\end{problem}



\section{Conclusion}\label{sec:conclusion}

The results suggest the following picture of where the power of cooperation comes from.

\paragraph{Synchronisation comes from block sizes across independent branches.}
The subtrees below a node are evaluated independently, so a bottom-up computation can interleave them freely, and a block of $k$ consecutive steps may take its $k$ nodes from $k$ different branches. The underlying automaton cannot compare such branches, but a block-size constraint can. In $D_k$ two components alternate along every chain, so a block contains at most one node of each chain (Step~3 of Thm~\ref{thm:main}). A block of at least $k$ steps must then contain exactly one node of each of the $k$ chains, so all chains are processed at the same pace, which forces equal lengths (Step~5). Each ingredient is necessary. Without branching (monadic trees, Prop.~\ref{prop:monadic}) there is a single thread and no extra power. With a single component a block may swallow consecutive nodes of one chain, so the size constraint only affects the total size of the tree (Prop.~\ref{prop:size}). Without a size constraint ($\ast$, $\le k$, $=1$, $\ge1$) blocks of length $1$ are always available (Remark~\ref{rem:next}), so nothing is constrained (Prop.~\ref{prop:collapse}).

\paragraph{Acyclicity of the quotient is the scheduling constraint.}
Lemma~\ref{lem:schedule} says that an assignment of nodes to homogeneous blocks of prescribed size describes a computation exactly when the dependencies between blocks (child before parent) form an acyclic graph. Homogeneity and sizes alone do not suffice (Example~\ref{ex:cycle}). This turns the question of which interleavings of independent branches exist into a question about partitions of the tree, and it is the tool behind the synchrony argument.

\paragraph{The $t$-mode behaves differently.}
There a block ends not because it has reached a number of steps but because its component is stuck, which is a local property of the frontier (Lemma~\ref{lem:tschedule}). A finished branch simply waits while another branch moves alone (Example~\ref{ex:tD2}), so the mechanism that synchronises branches in the $=k$ and $\ge k$ modes is absent, and the construction $D_k$ does not carry over. This does not show that the $t$-mode is regular. Whether stuckness can be used to synchronise branches in some other way is the main open question (Problem~\ref{prob:t}).

\paragraph{Summary.}
The $\ast$-, $\le k$, $=1$ and $\ge1$ modes add nothing to $\REC$, and all modes are regular on words. In the $=k$ and $\ge k$ modes two components are necessary and sufficient to leave $\REC$, and the inclusion structure of the resulting classes is determined by sizes and divisibility. The open questions of this paper concern the $t$-mode and the hierarchy in the number of components (Section~\ref{sec:open}).

\section*{Declaration on the Use of Artificial Intelligence}

The author acknowledges the use of ChatGPT (OpenAI) as an AI-assisted tool during the preparation of this manuscript. It was used to improve the clarity, readability, and presentation of the text, refine the language, and assist in organising and articulating certain explanations. The AI tool was not used as a substitute for the author's mathematical reasoning, research contributions, or verification of results. The author takes full responsibility for the content, accuracy, originality, and integrity of the manuscript.


\end{document}